# Chemistry and System Size Determine the Deployment of Fine-Tuned NEP89 and MatterSim Potentials

Jiayu Tang [a,b,c], Rong Sun [a,c], Jibao Lu [a,c*]

[a] Shenzhen Institutes of Advanced Technology, Chinese Academy of Sciences, Shenzhen 518055, China

[b] Southern University of Science and Technology, Shenzhen, 518055, China

[c] Shenzhen Institute of Advanced Electronic Materials, Shenzhen Institutes of Advanced Technology, Chinese Academy of Sciences, Shenzhen, 518103, China

[*] Corresponding Author: jibao.lu@siat.ac.cn

## Abstract

Fine-tuned universal interatomic potentials are routinely validated by fixed-configuration errors, yet how native fine-tuning affects relaxed structures, starting-point consistency, localized chemical errors, and computational cost is rarely assessed jointly. We benchmark base NEP89 and MatterSim on 9,989 OQMD crystals and compare base and fine-tuned models across five target systems. Each base model reaches equivalent endpoints from unrelaxed and DFT-relaxed starts (~95%), sharing 200 non-equivalent structures (~10× above random chance). Fine-tuning lowers static errors by 7.1–98.6%, yet increases post-relaxation RMSD and volume error for both in lithium-battery materials (mainly transition-metal Li–O) and halide perovskites (notably F-containing) while reducing both in Nb–Ta–Ti–Hf alloys. MatterSim yields lower static errors (OQMD force MAE 0.042 vs. 0.094 eV/Å; all 14 fine-tuned comparisons) and runs faster up to 8,192 atoms, whereas NEP89 is faster beyond 8,192 atoms and scales to 54,000 atoms in ~2 GiB (past MatterSim's 21,296-atom limit), guiding deployment by chemistry, task, and size.

## 1 Introduction

Atomistic simulation links the composition and structure of materials to their stability, dynamics, and functional response. Kohn–Sham density functional theory (DFT) offers a broadly transferable quantum-mechanical description and underpins high-throughput resources such as the Materials Project and the Open Quantum Materials Database (OQMD) [1–5]. Its computational cost, which typically grows cubically with system size, nevertheless restricts routine calculations to a few hundred atoms and limited configurational sampling. Classical force fields reach far larger length and time scales, but their fixed functional forms and chemistry-specific parameterizations limit transferability across bonding environments. Machine-learning interatomic potentials (MLIPs) bridge these two regimes by learning the potential-energy surface from electronic-structure data, providing energies, forces, and stresses at a small fraction of the cost of DFT [6–9].

For more than a decade, MLIPs were developed mainly for individual elements, compounds, or narrowly defined chemical domains, so each new composition or phase required a dedicated training set and a new fit [6–12]. The growth of standardized first-principles repositories and relaxation-trajectory datasets has changed this practice. Universal, or foundation, interatomic potentials are pretrained on large and diverse collections of atomistic configurations that span crystalline solids, relaxation trajectories, strained and thermally perturbed structures, molecular-dynamics snapshots, and, for some models, molecules, liquids, surfaces, and amorphous phases. Representative examples include M3GNet, CHGNet, MACE-MP-0, SevenNet, EquiformerV2 models trained on OMat24, Orb-v3, MatterSim, and NEP89 [13–20]. These models can be applied directly across much of the periodic table or used as starting points for domain-specific fine-tuning, which promises to replace system-by-system potential development with reusable models for screening and production simulations.

The rapid proliferation of universal MLIPs has made task-aligned evaluation as important as model development. Matbench Discovery, a widely used community benchmark for prospective inorganic crystal-stability screening, relaxes unrelaxed candidate structures with each model and has shown that stability-classification performance can rank models differently from conventional regression metrics [21]. The CHIPS-FF framework extends evaluation to elastic constants, phonons, defects, surfaces, interfaces, and amorphous phases while recording computational cost [22], and UniFFBench compares model predictions with experimental structures and mechanical properties of minerals [23]. Property-specific studies have assessed phonons [24,25], elastic moduli [26], solid ion conductors [27], surfaces [28], crystal-structure prediction [29], and alloy formation energies [30], and broad assessments report pronounced domain dependence [31]. Collectively, these efforts show that model rankings depend on the target observable and the data regime. A related lesson concerns the link between single-point errors and simulation outcomes. Fu et al. showed that low force errors do not guarantee stable or physically faithful molecular-dynamics simulations [32], Deng et al. identified a systematic softening of universal potential-energy surfaces [33], and Dramko et al. demonstrated that trajectory-level fine-tuning can improve relaxed structures even while force errors increase [34]. Single-point accuracy is therefore a necessary but incomplete measure of how a potential behaves in the workflows for which it is deployed.

Fine-tuning has become the standard route for adapting foundation potentials to specific material classes, and recent studies consistently report large reductions in energy, force, and stress errors after adaptation [26,35,36]. The principal risks examined so far are catastrophic forgetting outside the target domain and the correction of potential-energy-surface softening [33,37]. Much less is known about how fine-tuning, validated in the usual way by errors on fixed reference configurations, affects the structures that the adapted model produces within its own target domain. Four practical questions remain open when foundation potentials are used in materials workflows. First, it is unclear whether lower static errors after native fine-tuning translate into closer agreement with DFT-relaxed geometries under variable-cell relaxation. Second, existing benchmarks score relaxation endpoints against DFT references [21,29], but rarely test whether the same model reaches equivalent endpoints from unrelaxed and DFT-relaxed starting structures, which separates starting-point sensitivity from systematic model error. Third, dataset-wide averages can hide chemically localized error concentrations that determine whether a model is reliable for a given chemistry [30,31]. Fourth, speed and memory benchmarks are usually reported separately from accuracy, for base models and fixed system sizes [18,20,38–40], so the runtime crossover and memory limits of the same checkpoints whose accuracy has been characterized are rarely established. Because these questions concern the same models used in the same workflows, they are most informative when answered together under a common protocol.

NEP89 and MatterSim provide a contrasting pair for addressing these questions. NEP89 is an 89-element neuroevolution potential that combines radial and angular descriptors with a compact neural network, is trained on 537,641 DFT-labeled structures compiled from 11 sources, and is implemented in GPUMD for highly parallel GPU execution [20,41,42]. MatterSim was developed through large-scale, uncertainty-guided sampling of compositions, temperatures, and pressures [19]; the publicly released MatterSim-v1.0.0-5M checkpoint is an approximately five-million-parameter graph neural network of the M3GNet family with explicit many-body interactions, trained on approximately six million first-principles structures [13,19,43]. Both models are widely used, and both come with native fine-tuning workflows. Published evaluations have documented the strong performance of MatterSim for phonons, elastic properties, and ion transport [24–27], and the competitive accuracy and high computational efficiency of NEP89 [20]. Comparing the two potentials therefore evaluates two complete, deployable foundation-model workflows that differ in representation, pretraining data, training algorithm, fine-tuning pipeline, and computational backend. This integrated comparison reflects the practical choice that researchers face when selecting and adapting a universal potential for production simulations.

In this work, we conduct a unified, multi-dimensional benchmark of NEP89-20250409 and MatterSim-v1.0.0-5M. A set of 9,989 randomly sampled OQMD crystals, each pairing an unrelaxed input structure with its terminal DFT-relaxed structure, is used to assess zero-shot energies, forces, and stresses, local relaxation drift from DFT-relaxed geometries, and endpoint consistency between relaxations started from the two structures [4,5]. Five target systems are then used to evaluate native fine-tuning: lithium-battery-related materials, halide perovskites, and oxide perovskites curated from OQMD; body-centered-cubic (bcc) high-entropy alloys from the HEA25 dataset; and Nb–Ta–Ti–Hf refractory alloys [44,45]. These systems were chosen to span distinct bonding regimes, from ionic and redox-active lithium compounds and soft, halogen-diverse halide frameworks to transition-metal oxide frameworks and chemically disordered metallic alloys. Each system also supports a natural internal stratification, including transition-metal-bearing and transition-metal-free Li–O compounds, F-, Cl-, Br-, and I-containing perovskites, ternary and quaternary oxides, and alloys with increasing numbers of principal elements, which makes it possible to locate errors within each class rather than only between classes. Training, validation, and test partitions are kept disjoint for every target system. Base and fine-tuned models are compared on property prediction at fixed reference configurations and, where suitable reference structures exist, on variable-cell relaxation, using atomic root-mean-square displacement (RMSD) and cell-length, cell-angle, and volume errors as geometric measures. Computational performance is measured on an NVIDIA A100 80 GB GPU for $Nb_7Ti_9$ supercells containing 2,000 to 54,000 atoms, recording runtime, atomic throughput, and sampled peak GPU memory.

Our benchmark reveals complementary strengths across predictive accuracy, relaxation behavior, chemical transferability, and computational scalability. Base MatterSim yields lower mean errors than base NEP89 on the random OQMD benchmark, and fine-tuned MatterSim records lower mean errors in all 14 comparable material–property combinations. Fine-tuning reduces mean property-prediction errors for both models in every target system, yet in lithium-battery-related materials and halide perovskites it increases the mean atomic RMSD and volume error after variable-cell relaxation for both models, whereas in the Nb–Ta–Ti–Hf alloys it reduces both quantities. Composition-resolved analysis traces the largest deviations to transition-metal-bearing Li–O compounds, fluorine-containing perovskites, and alloys with more principal elements. Each potential reaches structurally equivalent endpoints from unrelaxed and DFT-relaxed starting structures for approximately 95% of the OQMD set, and 200 structures are sensitive to the starting point for both models. On the A100 GPU, MatterSim is faster for supercells of 2,000 to 8,192 atoms, whereas NEP89 is faster at 11,664 and 16,000 atoms, maintains a memory footprint of about 2 GiB, and completes all evaluations up to 54,000 atoms; MatterSim exceeds the available GPU memory at 21,296 atoms. These results demonstrate that foundation potentials and their fine-tuned checkpoints should be evaluated jointly across static accuracy, relaxation fidelity, starting-point consistency, chemical subsets, and computational cost, providing actionable guidance for selecting and deploying universal MLIPs according to target chemistry and system scale. The remainder of the paper is organized as follows. Section 2 describes the datasets, fine-tuning procedures, and evaluation protocols; Section 3 presents the results; Section 4 discusses their implications; and Section 5 summarizes the conclusions.

## 2 Methods

### 2.1 Benchmark Design and Evaluation Framework

The benchmark compares two publicly available universal machine-learning foundation models: NEP89 (version NEP89-20250409) and MatterSim (version MatterSim-v1.0.0-5M). NEP89 is an 89-element universal potential based on the neuroevolution potential architecture, trained on 537,641 density functional theory (DFT) labeled structures compiled from 11 sources; the original release from April 2025 was evaluated here [20,41,42]. MatterSim-v1.0.0-5M is a five-million-parameter graph neural network foundation model developed by Microsoft, trained on approximately six million first-principles labeled structures [19,43]. Both models are distributed with native fine-tuning workflows [42,46]. This benchmark evaluates the baseline performance of both foundation models on a random sample of inorganic crystals and assesses their capacity for domain-specific fine-tuning.

The benchmark suite comprises two evaluation tiers: a broad random baseline and five domain-specific target datasets. These target datasets span three functional crystal classes curated from the Open Quantum Materials Database (OQMD) [4,5,47], namely lithium-battery-related materials, halide perovskites, and oxide perovskites, alongside two specialized metallic systems: body-centered-cubic (bcc) high-entropy alloys from the HEA25 repository [44,48] and refractory alloys from a dedicated Nb–Ta–Ti–Hf dataset [45]. The random OQMD baseline pairs fully relaxed DFT structures with their corresponding unrelaxed initial configurations, enabling direct tests of whether a potential reaches structurally equivalent relaxed endpoints from different starting geometries. In contrast, the five target datasets focus on reference configurations to evaluate property prediction and local relaxation drift under machine-learning potentials. For each target dataset, training, validation, and test sets were kept as disjoint partitions so that no test structure was used for training or checkpoint selection.

Because universal foundation models are pretrained on extensive open-access crystal repositories, we examined the training lineages of both potentials and systematically screened for structural overlap. Although OQMD was not indexed as a primary training source for NEP89, the NEP89 training set incorporates 5,597 UNEP-v1 configurations derived from OQMD and Materials Project seed structures, establishing an indirect lineage. We therefore performed a periodic-structure overlap screen between all 537,641 NEP89 training configurations and the 9,989 evaluable OQMD test structures (excluding 11 single-atom cells lacking complete model outputs). Candidate structures were matched under periodic boundary conditions following Niggli reduction using pymatgen [49], requiring identical stoichiometry, element types, and atom counts. Within this scope, only six OQMD test structures matched NEP89 training configurations under strict thresholds (atomic-position RMSD within 0.001 Å, cell-length differences within 0.01%, and lattice-angle differences within 0.01°), while 85 met a broader near-neighbor similarity threshold (RMSD within 0.05 Å and volume difference within 1%). For MatterSim, because its complete pretraining corpus has not been publicly released for structure-by-structure auditing, exact overlap cannot be independently verified, though shared crystal prototypes and common upstream repositories (such as ICSD and the Materials Project) likely introduce indirect overlap for both models. Accordingly, this benchmark evaluates the comparative fidelity, relaxation stability, and fine-tuning efficacy of both potentials under standardized testing conditions.

Across the five target material systems (lithium-battery-related materials, halide perovskites, oxide perovskites, bcc high-entropy alloys, and Nb–Ta–Ti–Hf refractory alloys), base NEP89, fine-tuned NEP89, base MatterSim, and fine-tuned MatterSim are compared on the corresponding test sets across two complementary simulation tasks. The first task evaluates reference-structure property prediction: atomic coordinates and unit-cell parameters remain fixed at their DFT reference geometries, and model predictions are evaluated directly against the DFT labels. In this setting, each model predicts total potential energy, atomic forces derived from the negative gradient of energy with respect to atomic coordinates, and virial cell stresses obtained from the derivative of energy with respect to strain. This static evaluation measures how accurately each potential reproduces the local potential energy surface and its first-order gradients near DFT-relaxed configurations. The second task evaluates variable-cell structural relaxation: for material systems possessing verified DFT-relaxed structures, optimizations are initiated from these configurations while atomic coordinates and lattice vectors vary simultaneously. The resulting relaxed endpoints are then compared directly with the initial DFT reference structures to quantify local relaxation drift and determine whether the potential preserves known DFT-relaxed geometries as stable local energy minima.

Statistical analyses treat individual structures as the primary sampling units. For each test set, we report the mean absolute error (MAE) to reflect central tendency alongside the 95th percentile error (P95) to quantify the upper tail of the error distribution. Statistical uncertainty in the mean and P95 errors is quantified using 1,000 non-parametric bootstrap resamples at the structure level [50]. For paired model comparisons, structures are resampled jointly to obtain 95% confidence intervals for differences in mean errors. Per-structure error distributions are reported separately. Each fine-tuned model is trained through a single, independent fine-tuning workflow. Furthermore, practical computational efficiency is benchmarked on a dedicated NVIDIA A100 80 GB PCIe GPU with a fixed software environment, numerical precision, and set of input configurations for both models. By recording formal wall-clock runtimes alongside execution completion rates across supercells scaling up to 54,000 atoms, this benchmark jointly characterizes the computational throughput and memory scalability of both architectures.

## 2.2 Datasets and Data Partitioning

The random benchmark comprises 9,989 paired configurations sampled from the Open Quantum Materials Database (OQMD), each containing a fully relaxed DFT structure with labeled total energy, atomic forces, and cell stresses, alongside its corresponding initial unrelaxed structure submitted at the start of the OQMD calculation pipeline. Using base NEP89-20250409 and MatterSim-v1.0.0-5M, these configurations are evaluated across two complementary testing protocols. In the static reference-structure test, atomic coordinates and unit-cell parameters remain fixed, and model-predicted energies, forces, and stresses are compared directly against the DFT labels. In the structural relaxation tests, variable-cell optimizations are performed from two distinct starting configurations: first, starting from the fully relaxed DFT structures to quantify local relaxation drift relative to the DFT reference structures; and second, starting from the unrelaxed initial input configurations to evaluate whether a model recovers the DFT-relaxed reference structure and whether the two starting points of the same structure relax to structurally equivalent endpoints. Because the OQMD calculation workflow enforces space-group symmetry during electronic convergence and ionic relaxation (e.g., via the ISYM setting in VASP), the DFT force components on atoms occupying special Wyckoff positions vanish along symmetry-forbidden directions.

The five target datasets evaluated for model fine-tuning encompass three functional crystal classes curated from OQMD and two specialized metallic alloy datasets. The OQMD-derived datasets comprise lithium-battery-related materials, halide perovskites, and oxide perovskites, partitioned into training, validation, and test sets of 12,724/1,604/1,251, 2,433/305/296, and 5,785/742/620 structures, respectively. For all three material systems, the training and validation sets comprise converged DFT configurations from OQMD relaxation chains, whereas the test sets contain only terminal DFT-relaxed structures with complete energy, atomic-force, and virial stress labels. The test structures in these datasets serve both to evaluate static property predictions and to initialize variable-cell relaxations against the corresponding DFT-relaxed references. Body-centered-cubic (bcc) high-entropy alloy configurations are obtained from the public HEA25 repository [44,48] with a training, validation, and test split of 2,847/356/356 structures. Because HEA25 provides energy, force, and stress labels on perturbed single-point configurations rather than fully relaxed DFT endpoints, it is used exclusively to evaluate static reference-structure property predictions. The refractory alloy dataset is obtained from the dedicated Nb–Ta–Ti–Hf repository established by Wang et al. [45], partitioned into 5,260/584/649 structures. This dataset provides energy and atomic-force labels without DFT stress tensors; accordingly, the complete test set of 649 structures is used to evaluate energy and force predictions. Within this test set, 201 configurations carry a DFT structure-optimization tag and are utilized for variable-cell relaxation benchmarks. Table 1 summarizes the scope and data partitioning across all datasets.

Table 1. Scope and partitioning of the random OQMD benchmark and the five target-material datasets.

| Dataset | Training | Validation | Test | DFT labels | Test-set structure type |
| --- | --- | --- | --- | --- | --- |
| Random OQMD | N/A | N/A | 9,989 pairs | Energy, forces, stress | Terminal DFT-relaxed structures (with DFT property labels) and the corresponding structures before DFT relaxation |
| Li-battery-related materials | 12,724 | 1,604 | 1,251 | Energy, forces, stress | Terminal DFT-relaxed reference structures (with DFT property labels) |
| Halide perovskites | 2,433 | 305 | 296 | Energy, forces, stress | Terminal DFT-relaxed reference structures (with DFT property labels) |
| Oxide perovskites | 5,785 | 742 | 620 | Energy, forces, stress | Terminal DFT-relaxed reference structures (with DFT property labels) |
| bcc high-entropy alloys | 2,847 | 356 | 356 | Energy, forces, stress | Structures with DFT property labels; not terminal DFT-relaxed structures |

| Dataset | Training | Validation | Test | DFT labels | Test-set structure type |
| --- | --- | --- | --- | --- | --- |
| Nb–Ta–Ti–Hf refractory alloys | 5,260 | 584 | 649 | Energy, forces | 649 structures with DFT property labels, including 201 structures tagged as DFT-optimized |

## 2.3 Model Fine-Tuning

Pretrained foundation models NEP89-20250409 (base NEP89) and MatterSim-v1.0.0-5M (base MatterSim) serve as parent models for downstream fine-tuning across the five target material systems: lithium-battery-related materials, oxide perovskites, halide perovskites, bcc high-entropy alloys, and Nb–Ta–Ti–Hf refractory alloys. For each target system, separate models are fine-tuned on the designated training partition, yielding five independently specialized model pairs. To assess practical deployability, fine-tuning adheres to the native, standard workflow established for each architecture. Because NEP89 and MatterSim differ in neural network descriptors, foundational training data, optimization algorithms, loss formulations, and convergence criteria, downstream evaluations capture the combined performance of each foundation model and its recommended fine-tuning protocol, and the observed differences are attributed to these complete workflows. Complete training configurations, software dependencies, and hardware allocations for both workflows are cataloged in Supplementary Information Section S2 and Table S4.

### 2.3.1 Fine-Tuning of NEP89

Fine-tuning of NEP89 employs the native GPUMD/NEP training engine [41,42] based on separable natural evolution strategies (SNES) [51], optimizing model parameters across up to 50,000 generations while tracking root-mean-square errors (RMSEs) for energy, Cartesian atomic forces, and virial stress tensors on both training and validation sets. For material systems containing labeled virial stresses, optimal checkpoints are selected using an empirical weighted score evaluated on the validation set:

$$Q_{\mathrm{NEP}} = \mathrm{RMSE}_{E}^{\mathrm{val}} + \mathrm{RMSE}_{F}^{\mathrm{val}} + 0.1\,\mathrm{RMSE}_{V}^{\mathrm{val}}$$

Because the Nb–Ta–Ti–Hf refractory alloy dataset lacks virial stress labels, its checkpoint-selection score simplifies to the unweighted sum of validation RMSEs for energy and atomic forces:

$$Q_{\mathrm{NEP}} = \mathrm{RMSE}_{E}^{\mathrm{val}} + \mathrm{RMSE}_{F}^{\mathrm{val}}$$

Because energy, force, and virial RMSEs possess disparate physical units and numerical scales, these weighted sums serve as internal heuristics for checkpoint selection within each material system and are not physically unified error metrics. Model performance is evaluated independently across separate energy, force, and stress metrics. Figure 1 tracks the evolution of component-wise validation RMSEs across training generations for all five target systems, indicating the selected optimal checkpoints: generation 46,800 for lithium-battery-related materials, generation 45,300 for halide perovskites, generation 4,500 for oxide perovskites, generation 42,100 for bcc high-entropy alloys, and generation 49,900 for Nb–Ta–Ti–Hf refractory alloys.

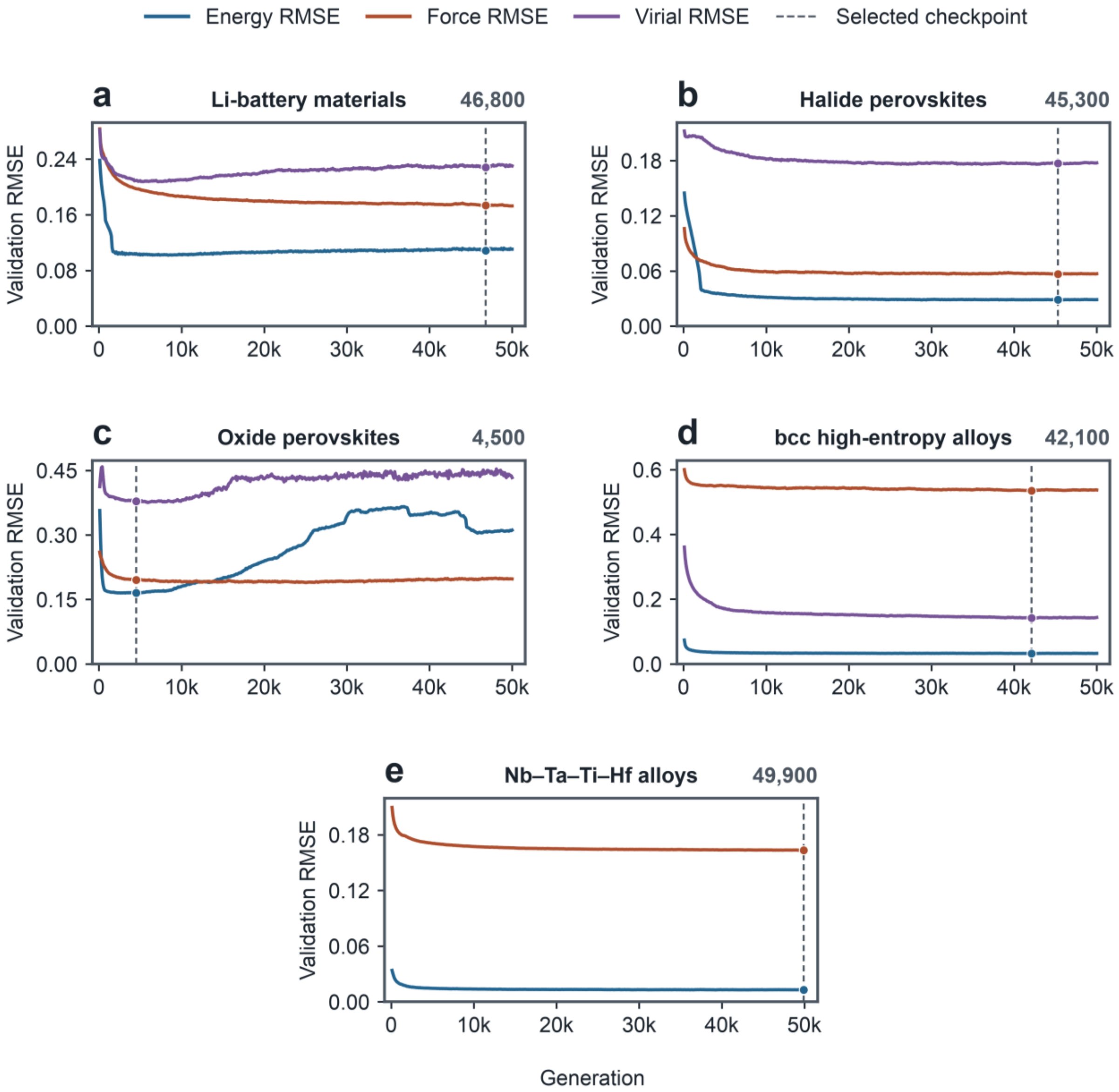

**Figure 1 | Component-wise validation RMSE trajectories during NEP89 fine-tuning across five target material systems.** Solid blue, orange, and purple curves represent validation RMSEs for energy, atomic forces, and virial tensors, respectively. Dashed vertical lines and circular markers designate the final checkpoints determined by the empirical selection score. Optimal checkpoints for lithium-battery-related materials, halide perovskites, oxide perovskites, bcc high-entropy alloys, and Nb–Ta–Ti–Hf refractory alloys correspond to generations 46,800, 45,300, 4,500, 42,100, and 49,900, respectively. Because the Nb–Ta–Ti–Hf dataset lacks virial labels, its checkpoint is selected using only the sum of energy and force RMSEs.

### 2.3.2 Fine-Tuning of MatterSim

Fine-tuning of MatterSim utilizes the official PyTorch-based training pipeline [43,46] with the AdamW optimizer [52], evaluating loss penalties via the Huber loss [53] applied to energy, atomic-force, and Cartesian stress residuals. For a given residual $r$ with threshold parameter $\delta$, the loss is defined quadratically when $|r| \leq \delta$:

$$h_\delta(r) = \frac{1}{2}r^2$$

and transitions to a linear penalty when $|r| > \delta$:

$$h_\delta(r) = \delta\left(|r| - \frac{1}{2}\delta\right)$$

The energy loss term, $L_E$, is evaluated from per-atom energy residuals in eV/atom; the force term, $L_F$, is computed from all Cartesian force components across all atoms in eV/Å; and the stress term, $L_S$, is evaluated from the full $3 \times 3$ Cartesian stress tensor in GPa. Each loss term is first averaged over its corresponding entries within the mini-batch. An identical threshold of $\delta = 0.01$ is applied across all three loss terms, corresponding to 0.01 eV/atom, 0.01 eV/Å, and 0.01 GPa, respectively. For material systems with labeled DFT stress tensors, the composite MatterSim training and validation loss is formulated as:

$$L_{\mathrm{MS}} = L_E + L_F + 0.1L_S$$

For the Nb–Ta–Ti–Hf dataset, which lacks stress labels, the stress penalty is omitted:

$$L_{\mathrm{MS}} = L_E + L_F$$

MatterSim evaluates validation loss at the conclusion of each epoch, updating the optimal checkpoint whenever validation loss decreases. Training proceeds for up to 1,000 epochs, governed by an early-stopping rule with a patience of 10 epochs that terminates training when the validation loss fails to improve for 10 consecutive epochs, retaining the checkpoint with the lowest recorded validation loss.

It is worth noting that while both NEP89 and MatterSim adopt nominal component weights of 1:1:0.1 for energy, force, and stress/virial terms, their formulations differ: the NEP89 selection score comprises unnormalized validation RMSEs, whereas the MatterSim loss is constructed from thresholded Huber penalties. Because these composite scores reflect distinct loss definitions and numerical scales, each serves exclusively to guide internal checkpoint selection within its respective workflow.

## 2.4 Property-Prediction Tests

Static property predictions are evaluated on reference configurations across both the random OQMD benchmark and the five domain-specific target test sets. For each structure, machine-learning interatomic potentials predict total potential energy, three-dimensional Cartesian forces on every atom, and unit-cell stresses, which are compared term by term against the corresponding DFT labels. The random OQMD benchmark and the three OQMD-derived target test sets use terminal DFT-relaxed reference structures. The bcc high-entropy alloy test set comprises perturbed configurations with DFT single-point labels. The Nb–Ta–Ti–Hf test set contains 649 trajectory configurations, including the 201 low-residual-force configurations selected for relaxation evaluation; The random OQMD benchmark evaluates the baseline prediction accuracy of base NEP89 and base MatterSim on a random sample of OQMD crystals. Meanwhile, the five target datasets (lithium-battery-related materials, oxide perovskites, halide perovskites, bcc high-entropy alloys, and Nb–Ta–Ti–Hf refractory alloys) are utilized to compare the property-prediction performance of the base models and their fine-tuned counterparts on target crystal structures.

Energy comparisons utilize the DFT total-energy labels stored in each test-data file, with all values reported in eV. The random OQMD, lithium-battery-related, oxide perovskite, and halide perovskite benchmarks use total-energy labels from their respective OQMD files, whereas the bcc high-entropy alloy and Nb–Ta–Ti–Hf refractory alloy tests use labels supplied by their respective repositories. Both the base and fine-tuned models of NEP89 and MatterSim output total potential energy. Because absolute total energies cannot be compared directly across disparate datasets, each model prediction is evaluated exclusively against the DFT label for the identical structure, without applying elemental reference corrections or arbitrary constant shifts. For a given structure $i$ containing $N_i$ atoms, the per-atom energy error is defined as:

$$\varepsilon_i^E = \frac{\left|E_i^{\mathrm{model}} - E_i^{\mathrm{DFT}}\right|}{N_i}$$

yielding an error in eV/atom. Atomic-force errors are evaluated at the structure level: the absolute differences between model predictions and DFT labels are first computed for each atom along the $x$, $y$, and $z$ Cartesian directions, and these residuals are subsequently averaged over all $3N_i$ force components in the structure:

$$\varepsilon_i^F = \frac{1}{3N_i} \sum_{a=1}^{N_i} \sum_{\alpha \in \{x,y,z\}} \left| F_{i,a,\alpha}^{\text{model}} - F_{i,a,\alpha}^{\text{DFT}} \right|$$

expressed in eV/Å.

Model-predicted stresses and DFT stress labels follow a standardized sign convention where tensile stress is positive and compressive stress is negative. Outputs from both NEP89 and MatterSim are processed through a unified analysis script in Voigt order ($xx$, $yy$, $zz$, $yz$, $xz$, $xy$) and converted from internal units of $\text{eV/Å}^3$ to GPa using the exact conversion factor:

$$1\ \text{eV/Å}^3 = 160.21766208\ \text{GPa}$$

The overall stress error for structure $i$ is defined as the equally weighted mean absolute error across the six Voigt components:

$$\varepsilon_i^{\sigma} = \frac{160.21766208}{6} \sum_{k \in \{xx,yy,zz,yz,xz,xy\}} \left| \sigma_{i,k}^{\text{model}} - \sigma_{i,k}^{\text{DFT}} \right|$$

in GPa. To distinguish volumetric from shear contributions to the stress error, mean absolute errors are also analyzed separately for the three normal components ($xx$, $yy$, $zz$) and the three shear components ($yz$, $xz$, $xy$). For the Nb–Ta–Ti–Hf refractory alloy dataset, which lacks labeled DFT stress tensors, evaluation is restricted to energy and atomic-force errors.

Statistical metrics are aggregated by treating each structure as an independent sampling unit. For a test set containing M valid structures, the mean absolute error (MAE) is defined as the arithmetic mean of the structure-level errors:

$$\text{MAE} = \frac{1}{M} \sum_{i=1}^{M} \varepsilon_i$$

Under this formulation, structures with different numbers of atoms contribute equal weight to the final MAE. Specifically, the total-energy error of each structure is divided by its atom count before averaging across structures, while atomic-force and stress errors are likewise aggregated within each structure prior to dataset-level averaging. Upper-tail error behavior is characterized by the 95th percentile (P95), representing the threshold below which 95% of structure-level errors reside.

## 2.5 Model Structure-Relaxation Tests from Different Starting Structures

Unlike static single-point evaluations, structure-relaxation tests allow atomic positions and unit-cell parameters to evolve dynamically, probing two complementary capabilities: first, local relaxation drift of DFT-relaxed configurations on the model potential-energy surface (PES); and second, the capacity of the model to execute end-to-end geometric optimization starting from unrelaxed input configurations.

### 2.5.1 Variable-Cell Optimization Protocol and Deformation Metrics

NEP89 and MatterSim employ an identical variable-cell optimization protocol, implemented with the BFGS optimizer and the FrechetCellFilter of the Atomic Simulation Environment (ASE) [54], that simultaneously adjusts atomic coordinates and lattice vectors, using a force-convergence threshold of 0.01 eV/Å. Single-point stress evaluations on the relaxed endpoints across all 9,989 structures in the random OQMD benchmark yield 95th percentile (P95) maximum absolute stress components of 0.0926 GPa for NEP89 and 0.0917 GPa for MatterSim, with 96.3% and 96.5% of structures below 0.1 GPa, confirming that residual stresses at the relaxed endpoints are small under this convergence threshold. Optimizer algorithms, numerical parameters, and program workflows are detailed in Supplementary Information Section S3.

Geometric deviations between model-relaxed endpoints and reference structures are quantified by atomic-position root-mean-square deviation (RMSD), relative cell-length error, cell-angle deviation, and relative volume change. Prior to calculating atomic RMSD, structures are aligned under periodic boundary conditions using the StructureMatcher module in pymatgen [49] to account for cell-origin shifts, atom indexing, and equivalent lattice representations (Supplementary Information Section S4). Atomic RMSD is calculated from the Cartesian displacements of corresponding atoms after global translation removal, evaluated in the average lattice of the matched cell representations:

$$\mathrm{RMSD} = \sqrt{\frac{1}{N}\sum_{\mathrm{i}=1}^{N}|\Delta \mathrm{r}_{\mathrm{i}}|^2}$$

where $N$ is the number of atoms and $\Delta r_i$ is the aligned Cartesian displacement of atom $i$, expressed in angstroms.

Unit-cell deformations are evaluated independently across cell lengths, angles, and volumes. The relative cell-length error, $\Delta L$, is defined as the mean relative discrepancy across lattice lengths $a$, $b$, and $c$:

$$\Delta L = \frac{1}{3}\left(\frac{|a_{\text{model}} - a_{\text{ref}}|}{a_{\text{ref}}} + \frac{|b_{\text{model}} - b_{\text{ref}}|}{b_{\text{ref}}} + \frac{|c_{\text{model}} - c_{\text{ref}}|}{c_{\text{ref}}}\right) \times 100\%$$

The cell-angle error, Delta theta, is defined as the mean absolute deviation across interaxial angles alpha, beta, and gamma:

$$\Delta \theta = \frac{|\alpha_{\text{model}} - \alpha_{\text{ref}}| + |\beta_{\text{model}} - \beta_{\text{ref}}| + |\gamma_{\text{model}} - \gamma_{\text{ref}}|}{3}$$

in degrees. The relative cell-volume error, Delta V, is defined as:

$$\Delta V = \frac{|V_{\text{model}} - V_{\text{ref}}|}{V_{\text{ref}}} \times 100\%$$

### 2.5.2 Local Relaxation Drift from DFT Ground States

Variable-cell relaxations are initiated from paired DFT-relaxed structures for the random OQMD benchmark using base NEP89 and base MatterSim, and for the lithium-battery-related, halide perovskite, and oxide perovskite test sets using both base and fine-tuned models. Each optimization proceeds from the DFT-relaxed structure to examine whether these configurations occupy stationary local minima on the model PES; structural deviations at the relaxed endpoints reveal residual forces, cell-driving stresses, or local PES distortions relative to DFT.

For the Nb–Ta–Ti–Hf refractory alloy benchmark, raw public records lack terminal electronic-convergence flags and DFT stress tensors. Among the 649 test configurations, 201 structures carry metadata identifying them as reference structures from DFT relaxation trajectories with maximum atomic forces not exceeding 0.05 eV/Å. These 201 structures are designated as low-residual-force trajectory configurations, and relaxation tests on this subset quantify structural displacement relative to these reference structures. Base NEP89, base MatterSim, and both fine-tuned models are relaxed from these 201 configurations.

For the bcc high-entropy alloy system, the HEA25 dataset was constructed using ideal body-centered-cubic lattice templates subjected to random volumetric and coordinate perturbations, followed by DFT single-point calculations without geometric relaxation. Because HEA25 contains neither unrelaxed starting geometries nor fully relaxed DFT reference structures, structure-relaxation benchmarking is not applicable; evaluation is restricted to static energy, force, and stress predictions.

### 2.5.3 End-to-End Optimization and Starting-Point Consistency

To evaluate end-to-end geometric relaxation under practical workflows, an independent benchmark was conducted across the 9,989 random OQMD samples starting from their initial unrelaxed configurations. Each unrelaxed starting structure was paired with its corresponding fully relaxed DFT structure by tracing verified calculation pipelines within the OQMD database, retaining unbranched calculation chains with verified initial inputs and fully converged terminal DFT steps (lineage reconstruction protocols and dataset screening statistics are detailed in Supplementary Information Section S1, Tables S1 and S2, and Supplementary Figure S9).

Following variable-cell relaxation, each model-optimized endpoint is compared with its paired DFT-relaxed reference to evaluate end-to-end optimization fidelity. To characterize the starting configurations independently of the model-relaxed endpoints, we also compare each original unrelaxed input directly with its paired DFT-relaxed structure. Of the 9,989 input–DFT pairs, 9,987 are successfully aligned using the two-stage periodic matching and Cartesian RMSD procedure described in Section 2.5.1 and Supplementary Information Section S4.1. Among the 9,987 successfully matched pairs, 68.98%, 77.49%, 82.75%, 92.41%, and 99.21% have atomic RMSD values not exceeding 0.01, 0.05, 0.10, 0.30, and 1.0 Å, respectively; 0.79% exceed 1.0 Å. Relative cell-volume differences are evaluated independently on all 9,989 pairs as $100\% \times |V_{\text{input}} - V_{\text{DFT}}| / V_{\text{DFT}}$. The fractions not exceeding 1%, 5%, 10%, and 20% are 37.72%, 62.99%, 70.68%, and 81.10%, respectively, while 18.90% exceed 20%. Thus, the starting configurations include both structures close to their DFT-relaxed references and structures with substantial lattice-volume differences.

To assess whether a potential converges to the same local energy minimum regardless of initial geometry, the relaxed endpoint obtained from an unrelaxed input configuration is compared directly with the endpoint obtained by the same potential initialized from the DFT-relaxed structure. Categorical equivalence is evaluated using the *fit()* method in pymatgen's StructureMatcher [49], requiring both optimizations to satisfy the 0.01 eV/Å force-convergence criterion with finite cell parameters. Matching tolerances are configured as: fractional lattice-length tolerance *ltol = 0.2*, normalized site-distance tolerance *stol = 0.3*, interaxial angle tolerance *angle_tol = 5 degrees*, *primitive_cell = True*, *scale = False*, *attempt_supercell = False*, and *allow_subset = False*. Disabling volume scaling (*scale = False*) preserves physical volume discrepancies between endpoints, while *attempt_supercell = False* and *allow_subset = False* enforce full, one-to-one site correspondence across identical species. Consistent with the length scale defined in Section 2.5.1, the site-distance tolerance *stol = 0.3* is dimensionless and normalized by the mean atomic length scale $\bar{l} = (V/N)^{1/3}$, so that the maximum site displacement after optimal alignment may not exceed 0.3 times this length scale. Species comparisons utilize the default SpeciesComparator, enforcing correspondence only between identical chemical elements while accounting for periodic translations, origin shifts, and atom re-indexing.

## 2.6 Composition-Resolved Error Partitioning

To resolve whether specific chemical compositions or component complexities exhibit distinct error profiles that are otherwise obscured by dataset-wide averages, evaluation structures within each material class are partitioned into compositional subsets. Lithium-battery-related materials are divided into halogen-containing lithium compounds, transition-metal-containing Li–O compounds, transition-metal-free Li–O compounds, and other lithium compounds. Halide perovskites are categorized by the halogen species present (F, Cl, Br, or I); oxide perovskites are partitioned into ternary and quaternary oxides; bcc high-entropy alloys are grouped from five- to nine-component configurations according to the number of elemental species in the unit cell; and Nb–Ta–Ti–Hf refractory alloys are stratified from unary to quaternary systems. Both static property-prediction errors and post-relaxation geometric deviations (atomic-position RMSD, cell-length discrepancy, and cell-volume error relative to DFT-relaxed configurations) are evaluated separately across these compositional groupings.

## 2.7 Computational Throughput and System-Size Scalability Benchmarks

To evaluate the computational efficiency and operational limits of NEP89 and MatterSim following fine-tuning on the Nb–Ta–Ti–Hf dataset, benchmarking is conducted across systematically expanded periodic supercells. A 16-atom periodic cell serves as the base template, which is expanded by identical integer multipliers along all three lattice directions to maintain constant stoichiometry and local coordination environments while isolating the effect of total atom count per structure. Eleven supercell configurations are evaluated, spanning $5 \times 5 \times 5$ to $15 \times 15 \times 15$ expansions corresponding to 2,000, 3,456, 5,488, 8,192, 11,664, 16,000, 21,296, 27,648, 35,152, 43,904, and 54,000 atoms per structure, respectively. Each evaluation batch comprises 100 identical supercells evaluated sequentially, resetting the calculator cache prior to each evaluation to guarantee independent single-structure evaluations without inter-structure tensor concatenation.

All benchmarks are executed on a dedicated NVIDIA A100 80 GB PCIe GPU under identical CPU allocations and process-scheduling protocols. Prior to formal timing, model checkpoints and input coordinates are loaded into memory, followed by three consecutive warm-up evaluations on structures of the target scale. These warm-up iterations eliminate transient initialization overheads, GPU kernel compilation latency, and memory-allocation setup, and their execution time is excluded from the formal benchmark. Following warm-up, NEP89 and MatterSim perform single-point property predictions across the full 100-structure workload, simultaneously outputting total potential energy, 3D Cartesian forces on all atoms, and the six independent components of the cell stress tensor. File input/output and model-loading durations are excluded from the formal calculation runtime, but are recorded separately as part of the total end-to-end wall-clock time.

Each supercell size is evaluated across five independent, repeated trials. For each trial, we record formal calculation runtime, per-structure latency, structural throughput (structures per second), atomic throughput (atoms per second), and peak GPU memory usage during formal computation, sampled with nvidia-smi and including device-context overhead (Supplementary Information Section S6 and Table S6; Table S6 reports the aggregate completion rate over all 500 structures across the five trials alongside the number of fully completed 100-structure trials). Performance metrics are reported as the median across the five trials, with statistical dispersion quantified by the interquartile range (IQR).

A structure calculation is classified as successfully completed only when total energy, all atomic force vectors, and all six stress components return finite numerical values. Program exceptions, NaN/infinite outputs, and CUDA out-of-memory (OOM) allocations are recorded as execution failures. The completion rate is defined as the ratio of successfully completed structures to the 100 submitted structures, and a given system size is designated as stably operable only when a model achieves a 100% completion rate across all five independent trials. These benchmarks provide a standardized comparison of computational throughput, latency scaling, and memory boundaries under controlled GPU hardware and defined supercell workloads.

# 3 Results

## 3.1 Randomly Sampled OQMD Benchmark

Across the 9,989 randomly sampled OQMD configurations, both base potentials provide reasonable zero-shot predictions on the DFT-relaxed reference structures, with base MatterSim recording lower average static errors than the more compact base NEP89. For total energy, the mean absolute error (MAE) is 0.185 eV/atom for MatterSim compared to 0.461 eV/atom for NEP89, with 95th percentile (P95) errors of 0.936 and 1.333 eV/atom, respectively. For Cartesian atomic forces, MatterSim achieves an MAE of 0.042 eV/Å (P95 of 0.137 eV/Å) versus 0.094 eV/Å (P95 of 0.305 eV/Å) for NEP89. Cell-stress predictions follow a similar trend, with MAEs of 0.885 GPa for MatterSim and 2.261 GPa for NEP89, and NEP89 exhibits a higher P95 stress error (5.514 GPa versus 3.157 GPa).

When these DFT-relaxed configurations are subsequently used as starting points for variable-cell structural relaxation, which probes local drift on the potential-energy surface (PES), MatterSim produces smaller mean deviations from the DFT reference structures (Figure 2). RMSD statistics use the 9,986 structures successfully aligned for both models under both starting conditions, whereas volume errors use all 9,989 paired endpoints. MatterSim yields a mean atomic-position RMSD of 0.075 Å (P95 of 0.419 Å) compared to 0.112 Å (P95 of 0.535 Å) for NEP89. Similarly, the mean relative cell-volume error is 4.95% (P95 of 16.8%) for MatterSim versus 6.85% (P95 of 19.63%) for NEP89. While both potentials produce relaxed structures that remain close to the starting DFT minima, MatterSim induces smaller local atomic rearrangements and lattice distortions. Notably, the structure-level distributions of Cartesian force errors (Figure 2b) and post-relaxation atomic RMSD (Figure 2d) are pronouncedly bimodal for both foundation models. This bimodality is consistent with the large fraction of high-symmetry configurations in high-throughput crystal repositories such as OQMD. Automated DFT pipelines enforce space-group symmetry, so atoms on special Wyckoff sites carry zero DFT force components along symmetry-forbidden directions. Both NEP89 and MatterSim predict a rotation- and permutation-invariant energy from local atomic environments and obtain forces as its negative gradient; their predicted forces therefore inherit the site symmetry of the structure, and the same components vanish to numerical precision (residual magnitudes below about $10^{-6}$ eV/Å). Symmetry-constrained structures consequently experience small driving forces and minimal atomic displacement during variable-cell optimization and populate the sharp near-zero error peak, whereas structures with lower site symmetry relax along a larger number of free coordinates and give rise to the broader secondary mode.

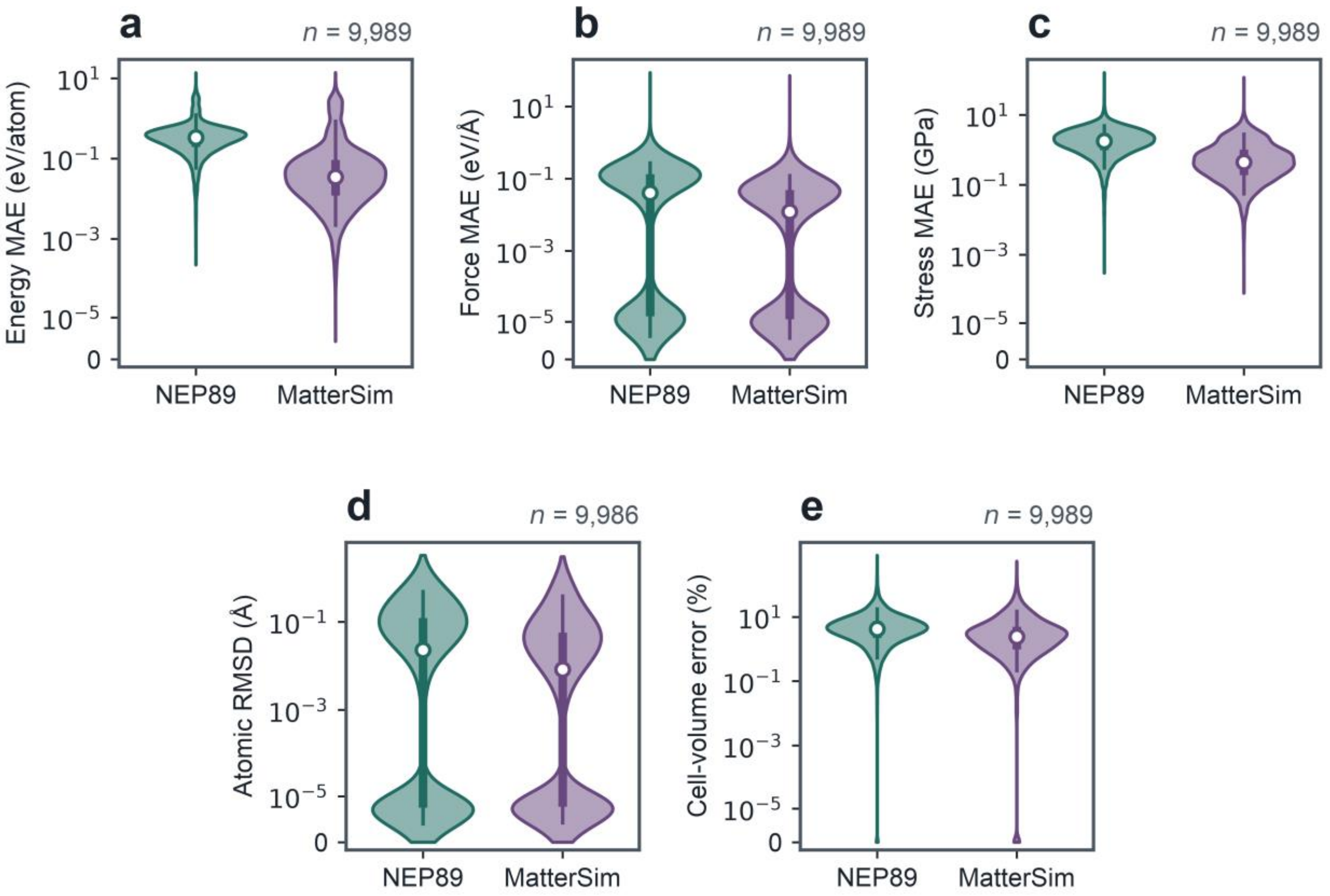

**Figure 2 | Baseline-model performance across 9,989 randomly sampled paired OQMD structures.** a–c, Structure-level errors in total energy (a), atomic forces (b), and cell stresses (c) evaluated on DFT-relaxed reference structures using base NEP89 and base MatterSim. d,e, Atomic-position RMSD (d) and relative cell-volume error (e) between model-relaxed endpoints and the corresponding DFT-relaxed reference structures after variable-cell relaxation initialized from the DFT-relaxed structures. Panel d uses the common set of 9,986 structures successfully aligned for both models under both starting conditions; panels a–c and e use all 9,989 structures. The violin envelopes show bounded kernel-density estimates within the observed data range; thin and thick vertical segments indicate empirical 5th–95th and 25th–75th percentile intervals, respectively, and open circles denote medians. Bootstrap resampling definitions are provided in Supplementary Information Section S5.

To test geometric optimization under realistic discovery scenarios, variable-cell relaxations were conducted starting from the unrelaxed initial configurations submitted prior to DFT optimization. All 9,989 relaxed endpoints produced by NEP89 achieved successful, species-resolved structural alignment with their paired DFT-relaxed reference structures. For MatterSim, two relaxed endpoints could not be matched to their DFT counterparts by StructureMatcher under the prescribed alignment procedure, despite having identical stoichiometries and atom counts. Continuous relaxation errors were quantified as atomic RMSD on the same common set of 9,986 successfully aligned structures used for the DFT-start comparison, and as cell-volume error on all 9,989 paired endpoints. Both potentials preserve most DFT-relaxed geometries within modest deviations, with MatterSim showing smaller average endpoint shifts than NEP89: mean atomic RMSD is 0.088 Å (P95: 0.506 Å) for MatterSim and 0.121 Å (P95: 0.613 Å) for NEP89, while mean cell-volume error is 5.25% (P95: 17.61%) and 6.93% (P95: 20.28%), respectively. Compared with relaxations initiated from DFT-relaxed structures, the full relaxation from unrelaxed starting points slightly increases RMSD and volume errors for both models (Figure 3a,b). Furthermore, when stratified by system size, configurations containing 11–20, 21–40, or more than 40 atoms exhibit systematically higher RMSD and volume deviations than smaller structures containing 2–10 atoms for both models (Supplementary Figures S1 and S3). Similar bimodal characteristics persist in the atomic RMSD distributions under end-to-end relaxation initialized from unrelaxed input configurations (Figure 3a). When an unrelaxed structure already has high site symmetry, the energy gradient remains within the symmetry-preserving subspace, symmetry-breaking displacements are not driven, and the atomic positions of the relaxed structure stay close to those of the paired DFT reference. Structures with lower site symmetry undergo larger atomic and lattice reorganization and populate the upper error mode.

Finally, to evaluate whether each model reaches structurally equivalent endpoints under the prescribed criteria regardless of initial geometry, the relaxed endpoint obtained from an unrelaxed starting structure was compared directly with the endpoint obtained by the same potential when initialized from the DFT-relaxed structure. Extending relaxation iterations for initially unconverged runs ensured that all four optimization sets across the 9,989 evaluable structures satisfied the force-convergence criterion (maximum atomic force below 0.01 eV/Å). Under the matching tolerances (ltol = 0.2, stol = 0.3, angle_tol = 5 degrees, and volume scaling disabled), 9,515 NEP89 samples (95.25%) and 9,579 MatterSim samples (95.90%) reach structurally equivalent endpoints from both starting configurations, whereas 474 samples (4.75%) for NEP89 and 410 samples (4.10%) for MatterSim yield non-equivalent endpoints (Figure 3c). The two non-equivalent subsets share 200 structures (approximately 2% of the benchmark), which are sensitive to the starting point for both models, whereas the remaining 274 NEP89 and 210 MatterSim cases are model-specific (lineage reconstruction and matching protocols are detailed in Section 2.5 and Supplementary Information Sections S1 and S4; full baseline errors and tiered matching statistics are provided in Supplementary Information Table S3 and Supplementary Figure S2).

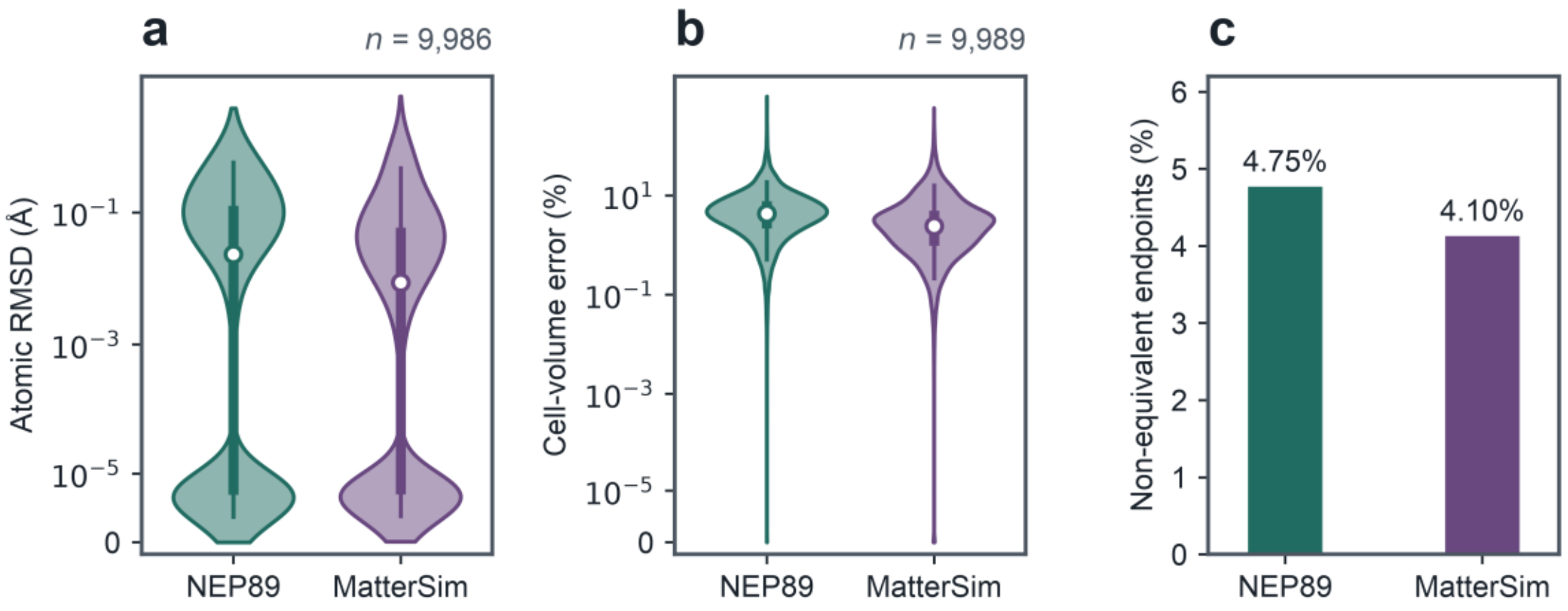

**Figure 3 | Relaxation from unrelaxed initial configurations and starting-point sensitivity across the random OQMD benchmark**. a,b, Atomic-position RMSD (a) and relative cell-volume error (b) between model-relaxed endpoints initiated from unrelaxed OQMD input structures and the corresponding DFT-relaxed reference structures. Panel a uses the common set of 9,986 structures successfully aligned for both models under both starting conditions, whereas panel b uses all 9,989 paired endpoints. c, Fraction of non-equivalent endpoints obtained by the same potential when initialized from unrelaxed input structures versus DFT-relaxed reference structures. The endpoint comparison uses all 9,989 force-converged paired structures; the bars indicate 474/9,989 (4.75%) for NEP89 and 410/9,989 (4.10%) for MatterSim. Bootstrap resampling definitions are detailed in Supplementary Information Section S5.

### 3.2 Reference-Structure Property Predictions across Five Material Systems

Domain-specific fine-tuning consistently enhances predictive accuracy on reference configurations across all five target material systems. Across every property with available DFT labels, fine-tuned models achieve lower mean absolute errors (MAEs) than their respective base models (Figure 4-6 and Table 2). The relative reduction in MAE spans 11.4% to 98.6% for NEP89 and 7.1% to 98.6% for MatterSim, demonstrating substantial yet system- and property-dependent gains. When ranked by relative improvement, the most pronounced error reductions occur in energy predictions for the Nb–Ta–Ti–Hf refractory alloy under NEP89 and for the bcc high-entropy alloy under MatterSim. Conversely, the smallest relative gains are observed for cell-stress predictions in oxide perovskites under NEP89 and halide perovskites under MatterSim. Detailed rankings of relative improvements across all models, properties, and material classes are compiled in Supplementary Information Table S5.

For the three OQMD-derived functional crystal classes, native fine-tuning markedly reduces energy, atomic-force, and cell-stress errors for both potentials, while maintaining a lower static-error baseline for fine-tuned MatterSim relative to fine-tuned NEP89. In lithium-battery-related materials (N = 1,251), fine-tuning reduces NEP89 MAEs from 0.274 eV/atom, 0.132 eV/Å, and 2.310 GPa to 0.062 eV/atom, 0.076 eV/Å, and 1.138 GPa, respectively; for MatterSim, the corresponding MAEs decrease from 0.088 eV/atom, 0.071 eV/Å, and 0.788 GPa to 0.033 eV/atom, 0.034 eV/Å, and 0.502 GPa. In halide perovskites (N = 296), NEP89 MAEs decrease from 0.133 eV/atom, 0.060 eV/Å, and 1.006 GPa for the base model to 0.021 eV/atom, 0.020 eV/Å, and 0.731 GPa after fine-tuning, while MatterSim MAEs drop from 0.039 eV/atom, 0.018 eV/Å, and 0.538 GPa to 0.010 eV/atom, 0.011 eV/Å, and 0.499 GPa. In oxide perovskites (N = 620), fine-tuning NEP89 lowers energy, force, and stress MAEs from 0.367 eV/atom, 0.123 eV/Å, and 2.214 GPa to 0.082 eV/atom, 0.076 eV/Å, and 1.962 GPa, respectively, whereas fine-tuned MatterSim reaches MAEs of 0.016 eV/atom, 0.025 eV/Å, and 1.131 GPa, down from base values of 0.167 eV/atom, 0.059 eV/Å, and 1.719 GPa.

In the metallic alloy systems, fine-tuning proves similarly effective. For bcc high-entropy alloys (N = 356), fine-tuning reduces NEP89 energy, force, and stress MAEs from 0.094 eV/atom, 0.355 eV/Å, and 2.645 GPa to 0.026 eV/atom, 0.290 eV/Å, and 1.057 GPa, respectively. For MatterSim, the corresponding errors decrease from 0.495 eV/atom, 0.249 eV/Å, and 5.503 GPa to 0.007 eV/atom, 0.124 eV/Å, and 0.286 GPa, demonstrating strong domain adaptability and yielding lower errors than fine-tuned NEP89 across all three properties. For the Nb–Ta–Ti–Hf refractory alloy dataset (N = 649), which provides DFT energy and atomic-force labels without stress tensors, fine-tuning lowers NEP89 energy and force MAEs from 0.608 eV/atom and 0.105 eV/Å to 0.008 eV/atom and 0.064 eV/Å, respectively. Fine-tuned MatterSim achieves still lower errors, reducing energy and force MAEs from 0.038 eV/atom and 0.058 eV/Å to 0.0015 eV/atom and 0.018 eV/Å. Across all 14 comparable material-system and target-property combinations evaluated in this study, fine-tuned MatterSim achieves lower mean errors than fine-tuned NEP89.

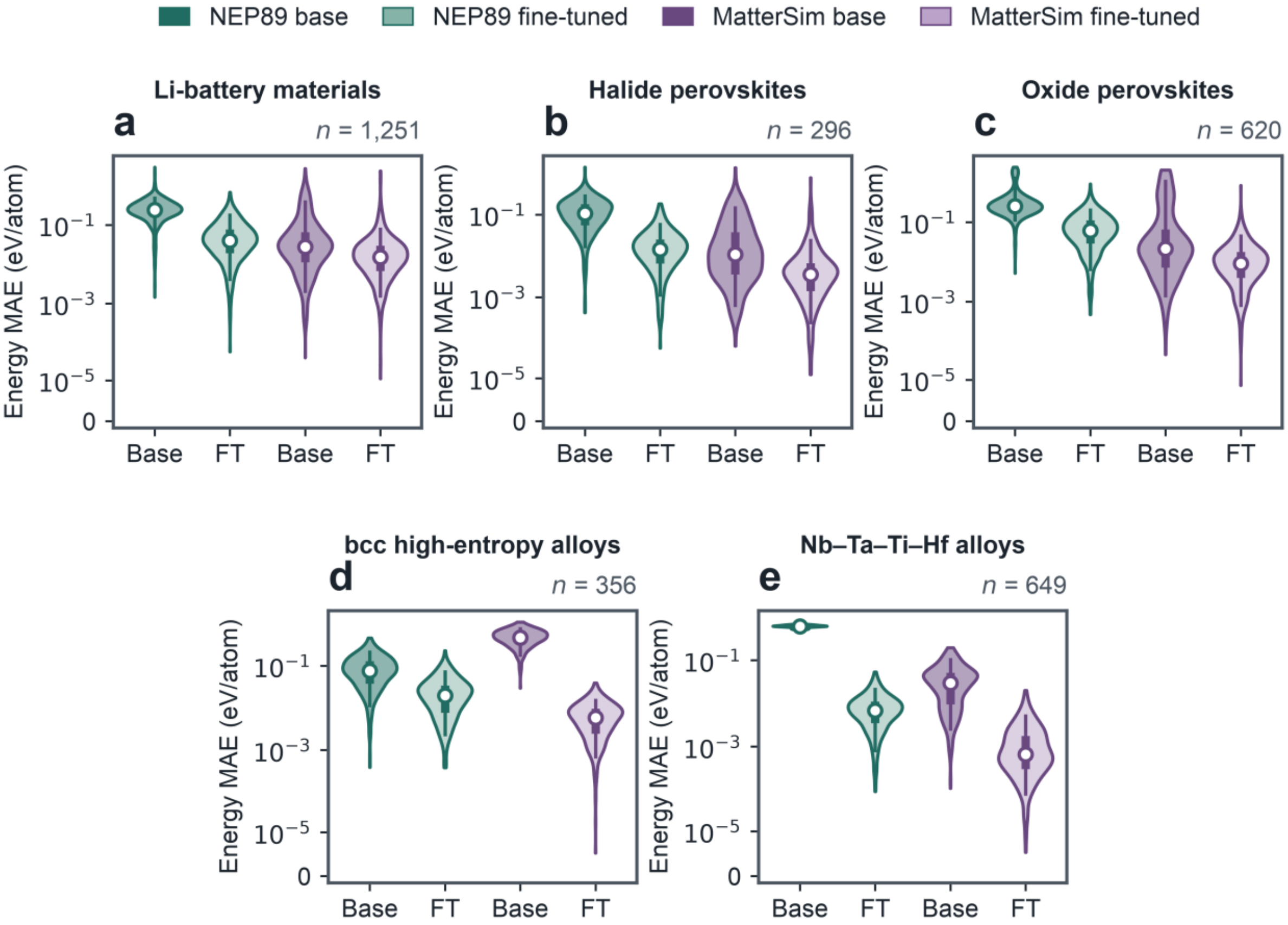

**Figure 4 | Structure-level energy prediction errors across five material systems.** Panels a–e show the distributions of energy mean absolute errors (MAEs, eV/atom) for Li-battery materials (n = 1,251), halide perovskites (n = 296), oxide perovskites (n = 620), bcc high-entropy alloys (n = 356), and Nb–Ta–Ti–Hf alloys (n = 649), respectively. Each panel compares the base and fine-tuned (FT) versions of NEP89 and MatterSim against DFT reference energies. Violin envelopes show kernel density estimates restricted to the observed error range. Thick and thin interior segments indicate the 25th–75th and 5th–95th percentile intervals, respectively, and open circles denote medians.

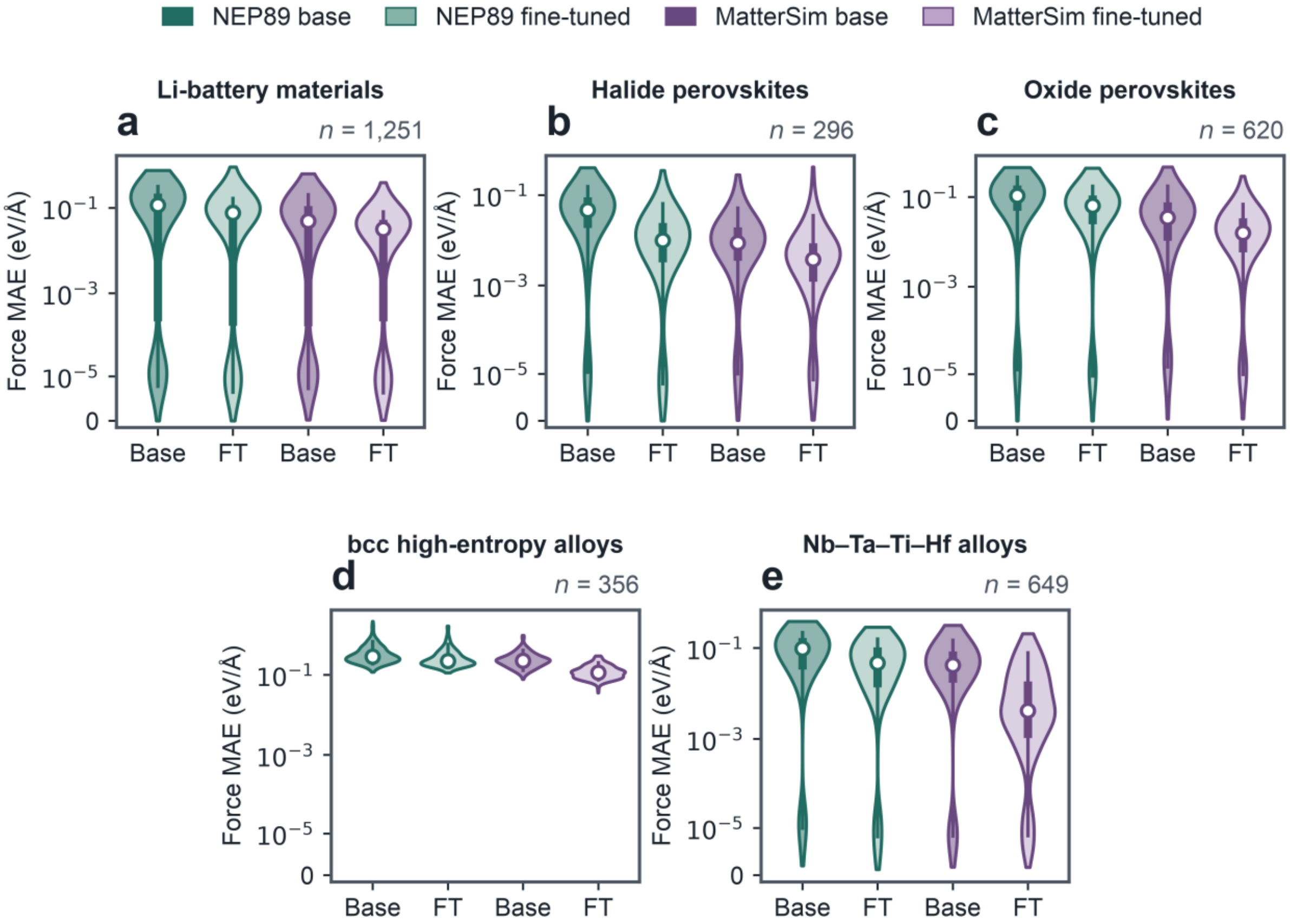

**Figure 5 | Structure-level atomic force prediction errors across five material systems.** Panels a–e show the distributions of atomic force mean absolute errors (MAEs, eV/Å) for Li-battery materials (n = 1,251), halide perovskites (n = 296), oxide perovskites (n = 620), bcc high-entropy alloys (n = 356), and Nb–Ta–Ti–Hf alloys (n = 649), respectively. Each panel compares the base and fine-tuned (FT) versions of NEP89 and MatterSim against DFT reference forces. Violin envelopes show kernel density estimates restricted to the observed error range. Thick and thin interior segments indicate the 25th–75th and 5th–95th percentile intervals, respectively, and open circles denote medians.

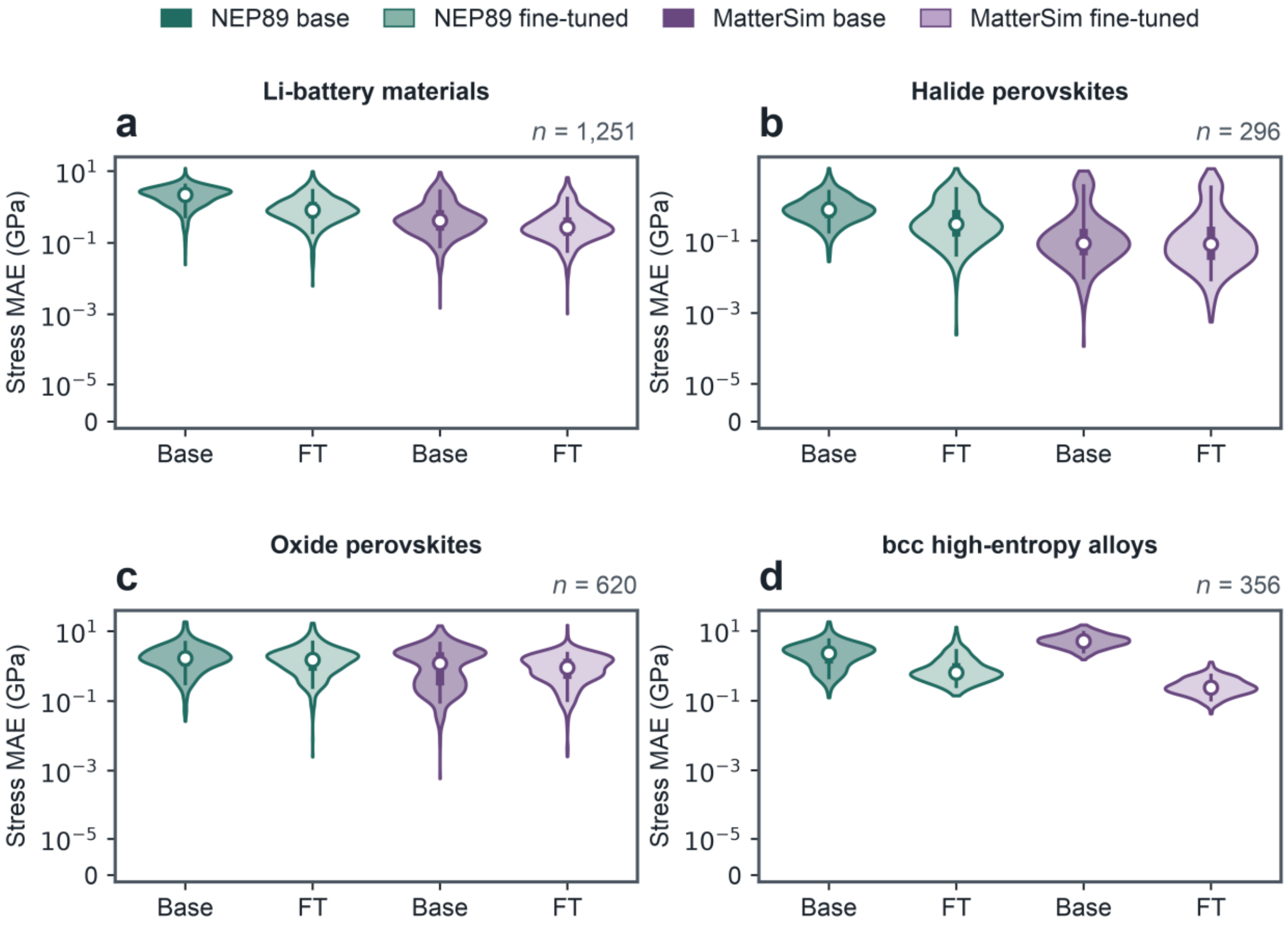

**Figure 6 | Structure-level cell stress prediction errors across four material systems.** Panels a–d show the distributions of cell stress mean absolute errors (MAEs, GPa) for Li-battery materials (n = 1,251), halide perovskites (n = 296), oxide perovskites (n = 620), and bcc high-entropy alloys (n = 356), respectively. Each panel compares the base and fine-tuned (FT) versions of NEP89 and MatterSim against DFT reference stresses. Violin envelopes show kernel density estimates restricted to the observed error range. Thick and thin interior segments indicate the 25th–75th and 5th–95th percentile intervals, respectively, and open circles denote medians. The Nb–Ta–Ti–Hf dataset lacks DFT stress tensors, so this system is omitted from the stress comparison.

Table 2 | Property-prediction errors on reference structures across five target material systems. Values are reported as MAE / P95 for each evaluated property. Dashes indicate properties not available in the source DFT labels. Bootstrap resampling definitions and detailed relative improvement percentages are provided in Supplementary Information Section S5 and Table S5.

| Material system | Model | N | Energy (eV/atom) | Force (eV/Å) | Stress (GPa) |
| --- | --- | --- | --- | --- | --- |
| Li-battery-related materials | Base NEP89 | 1,251 | 0.274 / 0.531 | 0.132 / 0.348 | 2.310 / 4.477 |
| Li-battery-related materials | Fine-tuned NEP89 | 1,251 | 0.062 / 0.198 | 0.076 / 0.186 | 1.138 / 3.216 |
| Li-battery-related materials | Base MatterSim | 1,251 | 0.088 / 0.425 | 0.071 / 0.224 | 0.788 / 3.061 |
| Li-battery-related materials | Fine-tuned MatterSim | 1,251 | 0.033 / 0.086 | 0.034 / 0.088 | 0.502 / 1.937 |
| Halide perovskites | Base NEP89 | 296 | 0.133 / 0.308 | 0.060 / 0.169 | 1.006 / 2.522 |
| Halide perovskites | Fine-tuned NEP89 | 296 | 0.021 / 0.063 | 0.020 / 0.071 | 0.731 / 3.035 |
| Halide perovskites | Base MatterSim | 296 | 0.039 / 0.160 | 0.018 / 0.056 | 0.538 / 3.665 |
| Halide perovskites | Fine-tuned MatterSim | 296 | 0.010 / 0.026 | 0.011 / 0.038 | 0.499 / 3.339 |
| Oxide perovskites | Base NEP89 | 620 | 0.367 / 1.395 | 0.123 / 0.303 | 2.214 / 5.246 |
| Oxide perovskites | Fine-tuned NEP89 | 620 | 0.082 / 0.220 | 0.076 / 0.190 | 1.962 / 5.431 |
| Oxide perovskites | Base MatterSim | 620 | 0.167 / 1.165 | 0.059 / 0.192 | 1.719 / 4.973 |
| Oxide perovskites | Fine-tuned MatterSim | 620 | 0.016 / 0.050 | 0.025 / 0.075 | 1.131 / 2.578 |
| bcc high-entropy alloys | Base NEP89 | 356 | 0.094 / 0.233 | 0.355 / 0.741 | 2.645 / 6.067 |
| bcc high-entropy alloys | Fine-tuned NEP89 | 356 | 0.026 / 0.078 | 0.290 / 0.631 | 1.057 / 3.021 |

| Material system | Model | N | Energy (eV/atom) | Force (eV/Å) | Stress (GPa) |
| --- | --- | --- | --- | --- | --- |
| bcc high-entropy alloys | Base MatterSim | 356 | 0.495 / 0.841 | 0.249 / 0.449 | 5.503 / 9.963 |
| bcc high-entropy alloys | Fine-tuned MatterSim | 356 | 0.007 / 0.017 | 0.124 / 0.219 | 0.286 / 0.598 |
| Nb–Ta–Ti–Hf refractory alloys | Base NEP89 | 649 | 0.608 / 0.685 | 0.105 / 0.240 | — |
| Nb–Ta–Ti–Hf refractory alloys | Fine-tuned NEP89 | 649 | 0.008 / 0.023 | 0.064 / 0.173 | — |
| Nb–Ta–Ti–Hf refractory alloys | Base MatterSim | 649 | 0.038 / 0.112 | 0.058 / 0.162 | — |
| Nb–Ta–Ti–Hf refractory alloys | Fine-tuned MatterSim | 649 | 0.0015 / 0.006 | 0.018 / 0.085 | — |

## 3.3 Structure-Optimization Results across Four Material Systems

Variable-cell structural relaxations are evaluated across four material systems with available DFT-relaxed or low-residual-force trajectory references: lithium-battery-related materials, halide perovskites, oxide perovskites, and Nb–Ta–Ti–Hf refractory alloys. Because the bcc high-entropy alloy dataset provides only perturbed single-point labels without relaxed DFT reference configurations, it cannot support structural-relaxation benchmarking against DFT-relaxed references and is excluded from this section. For the three OQMD-derived functional crystal classes, evaluations proceed from fully relaxed DFT configurations. For the Nb–Ta–Ti–Hf refractory alloy benchmark, 201 low-residual-force trajectory configurations (maximum atomic force not exceeding 0.05 eV/Å) serve as reference states to assess whether further model relaxation induces structural or lattice drift (predicted stresses on these configurations are shown in Supplementary Figure S4). For comparability, continuous geometric error metrics are evaluated exclusively on the common cohort of samples for which all four model variants (base NEP89, fine-tuned NEP89, base MatterSim, and fine-tuned MatterSim) achieve valid, species-resolved structural alignment with their paired reference structures under periodic boundary conditions (Figure 7 and Table 3). The numbers of evaluated structures are shown in Figure 7 and Table 3.

Composition-resolved RMSD and volume errors are summarized in Supplementary Figure S7, and detailed cell-length and cell-angle deviations are shown in Supplementary Figure S8.

For the three functional crystal systems, domain-specific fine-tuning presents an important divergence: while property-prediction errors at reference structures decrease markedly (Section 3.2), structural and volume errors after variable-cell relaxation do not uniformly improve. In lithium-battery-related materials (N = 1,251), fine-tuning increases the mean atomic RMSD and relative volume error from 0.118 Å and 4.98% for base NEP89 to 0.258 Å and 9.03% for fine-tuned NEP89, and from 0.104 Å and 5.82% for base MatterSim to 0.137 Å and 8.02% for fine-tuned MatterSim, respectively. Thus, both mean geometric errors increase after fine-tuning for both potentials, although fine-tuned MatterSim retains lower mean RMSD and volume deviations than fine-tuned NEP89. In halide perovskites (N = 296), mean RMSD and volume error increase from 0.114 Å and 6.66% for base NEP89 to 0.172 Å and 12.04% for fine-tuned NEP89, and from 0.056 Å and 6.70% for base MatterSim to 0.082 Å and 9.01% for fine-tuned MatterSim. The 95th percentile (P95) volume errors of fine-tuned NEP89 and fine-tuned MatterSim reach 37.55% and 22.10%, respectively, both substantially exceeding their base-model counterparts. In oxide perovskites (N = 620), fine-tuning NEP89 increases both mean RMSD (from 0.076 to 0.102 Å) and volume error (from 4.81% to 6.17%); for MatterSim, mean RMSD rises slightly from 0.056 to 0.065 Å, whereas mean volume error decreases from 5.65% to 5.41%. Across all three crystal systems, fine-tuned MatterSim records lower mean post-relaxation RMSD and volume deviations than fine-tuned NEP89.

In contrast to the functional crystal classes, fine-tuning reduces mean RMSD and volume deviation from the selected reference configurations in the Nb–Ta–Ti–Hf refractory alloy benchmark. Starting from the 201 low-residual-force trajectory configurations, fine-tuning reduces mean RMSD and volume error from 0.064 Å and 2.85% for base NEP89 to 0.062 Å and 0.82% for fine-tuned NEP89, and from 0.049 Å and 1.09% for base MatterSim to 0.033 Å and 0.63% for fine-tuned MatterSim, respectively. Both mean error metrics therefore decrease after fine-tuning for both models, with fine-tuned MatterSim exhibiting lower mean deviations than fine-tuned NEP89. At the upper tail of the error distribution, the RMSD P95 increases from 0.185 to 0.274 Å for NEP89, whereas for MatterSim it decreases from 0.163 to 0.121 Å. Mean cell-length errors, in contrast, increase after fine-tuning for both models, from 1.27% to 2.38% for NEP89 and from 1.34% to 1.63% for MatterSim, and mean cell-angle errors increase slightly (Table 3), so that the smaller volume errors partly reflect compensating changes in the individual lattice parameters.

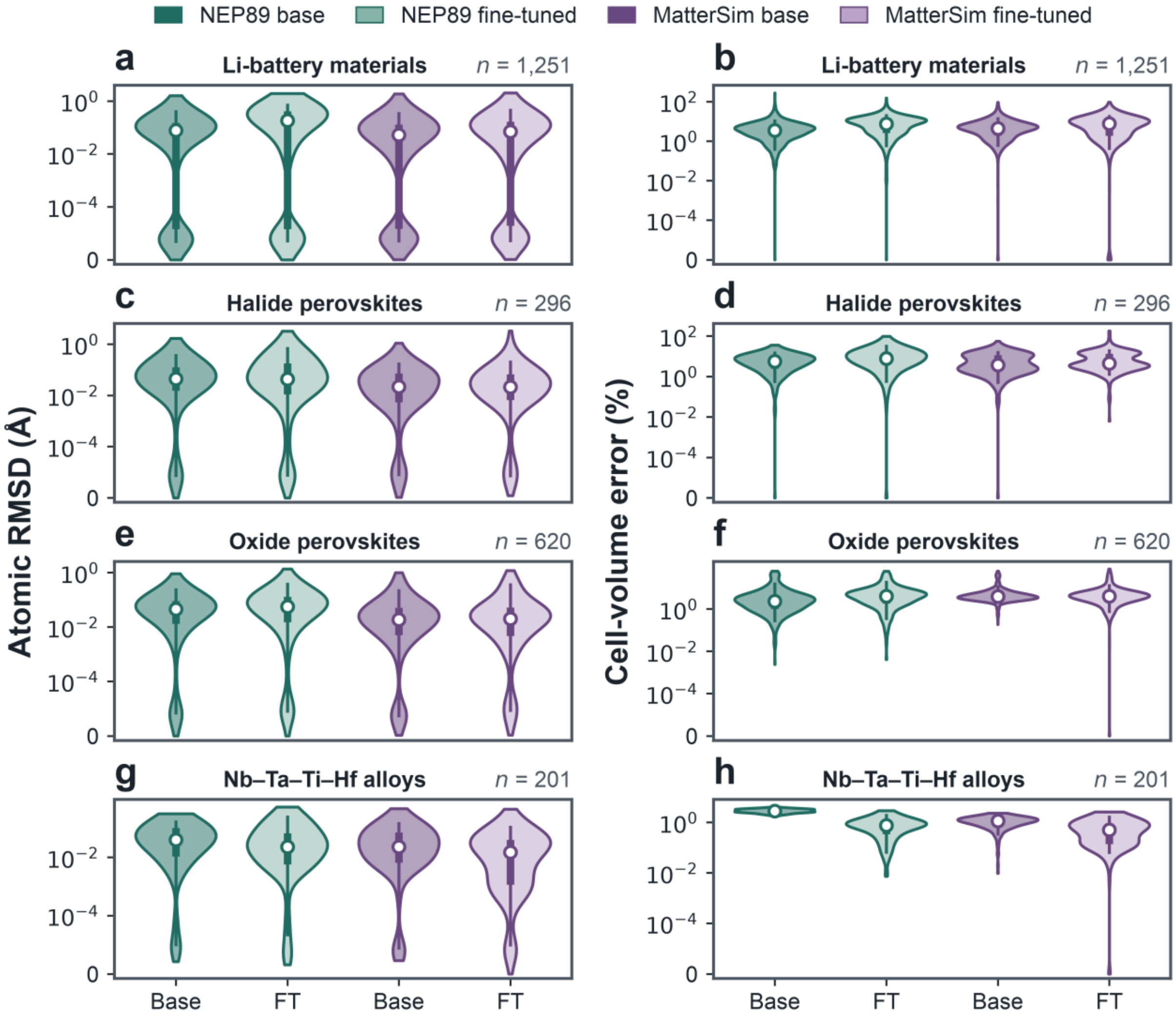

**Figure 7 | Structure-level geometric deviations after variable-cell relaxation across four material systems.** Distributions compare base and fine-tuned NEP89 and MatterSim models against reference configurations. Rows correspond to lithium-battery-related materials, halide perovskites, oxide perovskites, and Nb–Ta–Ti–Hf refractory alloys; the left column shows atomic-position RMSD, and the right column shows relative cell-volume error. Fully relaxed DFT structures serve as references for lithium-battery-related materials, halide perovskites, and oxide perovskites; low-residual-force configurations selected from DFT relaxation trajectories serve as references for Nb–Ta–Ti–Hf alloys. The violin envelopes show bounded kernel-density estimates within the observed data range; thin and thick vertical segments indicate empirical 5th–95th and 25th–75th percentile intervals, respectively, and open circles denote medians. Detailed cell-length and cell-angle error distributions are provided in Supplementary Information Figure S8.

**Table 3 | Structural and cell deviations of model-relaxed endpoints relative to reference configurations across four material systems.** Fully relaxed DFT structures serve as reference configurations for lithium-battery-related materials, halide perovskites, and oxide perovskites; low-residual-force configurations from DFT relaxation trajectories serve as references for Nb–Ta–Ti–Hf refractory alloys. Values are reported as mean / P95.

| Material system | Model | N | RMSD (Å) | Cell length (%) | Cell angle (°) | Volume (%) |
| --- | --- | --- | --- | --- | --- | --- |
| Li-battery-related materials | Base NEP89 | 1,251 | 0.118 / 0.448 | 2.34 / 8.04 | 0.669 / 2.998 | 4.98 / 12.59 |
| Li-battery-related materials | Fine-tuned NEP89 | 1,251 | 0.258 / 0.793 | 4.01 / 10.77 | 1.326 / 5.202 | 9.03 / 23.57 |
| Li-battery-related materials | Base MatterSim | 1,251 | 0.104 / 0.381 | 2.36 / 6.18 | 0.712 / 3.158 | 5.82 / 16.32 |
| Li-battery-related materials | Fine-tuned MatterSim | 1,251 | 0.137 / 0.506 | 3.10 / 7.71 | 1.030 / 4.802 | 8.02 / 20.85 |
| Halide perovskites | Base NEP89 | 296 | 0.114 / 0.410 | 2.73 / 6.75 | 0.437 / 2.480 | 6.66 / 17.05 |
| Halide perovskites | Fine-tuned NEP89 | 296 | 0.172 / 0.780 | 4.74 / 17.05 | 0.759 / 4.008 | 12.04 / 37.55 |
| Halide perovskites | Base MatterSim | 296 | 0.056 / 0.193 | 2.41 / 6.63 | 0.386 / 1.704 | 6.70 / 18.21 |
| Halide perovskites | Fine-tuned MatterSim | 296 | 0.082 / 0.232 | 3.08 / 7.42 | 0.388 / 1.623 | 9.01 / 22.10 |
| Oxide perovskites | Base NEP89 | 620 | 0.076 / 0.262 | 2.18 / 7.85 | 0.376 / 1.782 | 4.81 / 18.25 |
| Oxide perovskites | Fine-tuned NEP89 | 620 | 0.102 / 0.426 | 2.87 / 10.53 | 0.638 / 2.988 | 6.17 / 22.01 |
| Oxide perovskites | Base MatterSim | 620 | 0.056 / 0.244 | 2.17 / 6.10 | 0.321 / 1.466 | 5.65 / 13.47 |
| Oxide perovskites | Fine-tuned MatterSim | 620 | 0.065 / 0.411 | 2.17 / 7.79 | 0.366 / 1.844 | 5.41 / 15.24 |
| Nb–Ta–Ti–Hf refractory alloys[†] | Base NEP89 | 201 | 0.064 / 0.185 | 1.27 / 3.80 | 0.148 / 0.696 | 2.85 / 3.64 |

| Material system | Model | N | RMSD (Å) | Cell length (%) | Cell angle (°) | Volume (%) |
|---|---|---|---|---|---|---|
| Nb–Ta–Ti–Hf refractory alloys[†] | Fine-tuned NEP89 | 201 | 0.062 / 0.274 | 2.38 / 12.51 | 0.167 / 0.725 | 0.82 / 2.17 |
| Nb–Ta–Ti–Hf refractory alloys[†] | Base MatterSim | 201 | 0.049 / 0.163 | 1.34 / 5.49 | 0.137 / 0.819 | 1.09 / 1.77 |
| Nb–Ta–Ti–Hf refractory alloys[†] | Fine-tuned MatterSim | 201 | 0.033 / 0.121 | 1.63 / 5.72 | 0.179 / 1.148 | 0.63 / 1.86 |

[†] *For Nb–Ta–Ti–Hf refractory alloys, reference configurations are low-residual-force DFT structures (maximum atomic force ≤ 0.05 eV/Å) rather than verified fully converged DFT minima.*

## 3.4 Sources of Error across Chemical Compositions within the Same Material System

Partitioning evaluation structures into compositional subsets reveals pronounced local error disparities that are obscured by system-wide averages. In lithium-battery-related materials, transition-metal-containing Li–O configurations constitute the dominant subset (N = 584). For this group, fine-tuned NEP89 achieves energy, force, and stress MAEs of 0.046 eV/atom, 0.114 eV/Å, and 0.937 GPa, respectively, compared to 0.025 eV/atom, 0.054 eV/Å, and 0.428 GPa for fine-tuned MatterSim. In contrast, the transition-metal-free Li–O subset comprises only 54 structures. Both fine-tuned potentials exhibit higher energy and stress MAEs here than in the transition-metal-bearing group, whereas the force-error trend depends on the model: NEP89 reaches MAEs of 0.129 eV/atom, 0.130 eV/Å, and 2.204 GPa, while MatterSim records 0.061 eV/atom, 0.044 eV/Å, and 1.191 GPa. Relative to its base model, fine-tuning NEP89 reduces energy and force MAEs from 0.225 eV/atom and 0.156 eV/Å to these levels, and slightly reduces stress MAE from 2.226 to 2.204 GPa. For MatterSim, fine-tuning increases energy MAE from 0.038 to 0.061 eV/atom, slightly reduces force MAE from 0.049 to 0.044 eV/Å, and reduces stress MAE from 1.545 to 1.191 GPa. Furthermore, the transition-metal-bearing Li–O group accounts for the bulk of the increase in post-relaxation volume error: its mean volume error rises from 2.98% to 12.25% for NEP89 and from 6.99% to 11.68% for MatterSim. For other lithium compounds, mean volume error decreases from 6.28% to 4.87% for NEP89 but remains nearly unchanged for MatterSim, increasing slightly from 3.546% to 3.551% (Supplementary Figures S5–S7).

Compositional sensitivity is equally pronounced in perovskite crystals. In halide perovskites, the 97 fluorine-containing structures generate the highest force and stress errors for both models: force and stress MAEs reach 0.033 eV/Å and 1.711 GPa for fine-tuned NEP89, and 0.022 eV/Å and 1.332 GPa for fine-tuned MatterSim, compared to stress MAEs of only 0.112, 0.067, and 0.068 GPa for chlorine-, bromine-, and iodine-containing systems under MatterSim. The fluorine cohort also exhibits the largest mean relaxation volume error (19.15% for NEP89 and 16.40% for MatterSim), driving the system-wide volume error increase. In oxide perovskites, a systematic error divergence emerges between ternary ($N = 192$) and quaternary ($N = 428$) structures, with all models exhibiting higher energy MAEs on ternary oxides (0.127 vs. 0.062 eV/atom for NEP89; 0.030 vs. 0.010 eV/atom for MatterSim). Following relaxation, fine-tuned MatterSim slightly increases mean RMSD (0.0599 to 0.0602 Å) while reducing mean volume error (8.44% to 7.48%) on ternary oxides, whereas quaternary oxides experience a mild RMSD increase (0.054 to 0.068 Å) with nearly stable volume error (4.39% to 4.48%). Thus, the overall decrease in MatterSim volume error is driven by ternary systems, whereas the overall RMSD increase arises primarily from quaternary oxides. For fine-tuned NEP89, mean RMSD and volume errors increase across both cohorts, with ternary RMSD rising from 0.065 to 0.098 Å and volume error from 9.58% to 11.09%, while quaternary RMSD rises from 0.081 to 0.103 Å and volume error from 2.67% to 3.96% (Supplementary Figures S5–S7).

In metallic alloys, predictive accuracy depends strongly on chemical complexity. Across bcc high-entropy alloys grouped by the number of principal elements (five through nine components), fine-tuned MatterSim records lower energy, force, and stress MAEs than fine-tuned NEP89. In six-component structures, stress MAEs are 1.091 GPa for NEP89 versus 0.300 GPa for MatterSim; in eight-component alloys, force MAEs reach 0.318 eV/Å for NEP89 versus 0.128 eV/Å for MatterSim. In Nb–Ta–Ti–Hf refractory alloys, energy errors remain low across all component tiers, but atomic-force errors escalate with increasing elemental diversity: force MAE increases from ~$8.3 \times 10^{-6}$ eV/Å on unary structures to 0.131 eV/Å on quaternary alloys for NEP89, and from ~$9.5 \times 10^{-6}$ to 0.052 eV/Å for MatterSim (Supplementary Figures S5–S7). Because 198 of the 201 structures evaluated in relaxation benchmarks are binary alloys, reported relaxation metrics primarily reflect binary configurations.

### 3.5 GPU Computational Speed and Scalability Benchmarks

Computational throughput and memory scaling were benchmarked on a dedicated NVIDIA A100 80 GB PCIe GPU across periodic $Nb_7Ti_9$ supercells ranging from $5 \times 5 \times 5$ to $15 \times 15 \times 15$ expansions (2,000 to 54,000 atoms per structure). Each evaluation batch comprised 100 identical structures evaluated sequentially across five independent trials. Reported runtimes reflect formal single-point evaluations of total energy, Cartesian forces, and cell stresses, excluding data loading, warm-up runs, and file output. Performance metrics are reported as the median across trials with statistical dispersion quantified by the interquartile range. For small-to-medium supercells ($5 \times 5 \times 5$ to $8 \times 8 \times 8$, containing 2,000 to 8,192 atoms per structure), MatterSim exhibits shorter formal runtimes than NEP89, recording 23.925, 39.634, 62.961, and 92.900 s versus 88.895, 90.974, 92.471, and 95.455 s, achieving speedups of $3.72\times$, $2.30\times$, $1.47\times$, and $1.03\times$, respectively. However, while MatterSim execution time scales nearly linearly with atom count, the NEP89 runtime remains nearly flat over this range (88.895 to 95.455 s), closing the performance gap.

A crossover in computational speed occurs between the $8 \times 8 \times 8$ and $9 \times 9 \times 9$ supercells (Figure 8a). At $9 \times 9 \times 9$ (11,664 atoms) and $10 \times 10 \times 10$ (16,000 atoms), NEP89 completes the 100-structure workload in 99.238 s and 103.131 s, running $1.33\times$ and $1.77\times$ faster than MatterSim (132.398 s and 182.975 s), respectively. Atomic throughput reveals divergent scaling characteristics: MatterSim throughput plateaus at $\sim 8.36 \times 10^3$ to $8.82 \times 10^3$ atoms/s across operable sizes, whereas NEP89 throughput scales continuously with system size, rising from $2.25 \times 10^3$ to $3.76 \times 10^4$ atoms/s and surpassing MatterSim beyond the $8 \times 8 \times 8$ threshold (Figure 8b).

GPU memory usage establishes distinct operational boundaries for the two potentials. MatterSim peak GPU memory escalates rapidly from 9.17 GiB for the $5 \times 5 \times 5$ supercell to 67.69 GiB for the $10 \times 10 \times 10$ supercell. At 21,296 atoms per structure (the $11 \times 11 \times 11$ supercell), MatterSim fails due to CUDA out-of-memory errors during warm-up, precluding execution for all scales from $11 \times 11 \times 11$ to $15 \times 15 \times 15$. In contrast, NEP89 maintains a near-constant memory usage of 1.90 to 2.00 GiB across all evaluated scales, successfully completing all five trials up to the $15 \times 15 \times 15$ supercell containing 54,000 atoms per structure (Figure 8c,d). Thus, MatterSim provides higher throughput for small-to-medium systems, whereas NEP89 requires far less GPU memory and extends single-GPU evaluation to the largest supercells tested.

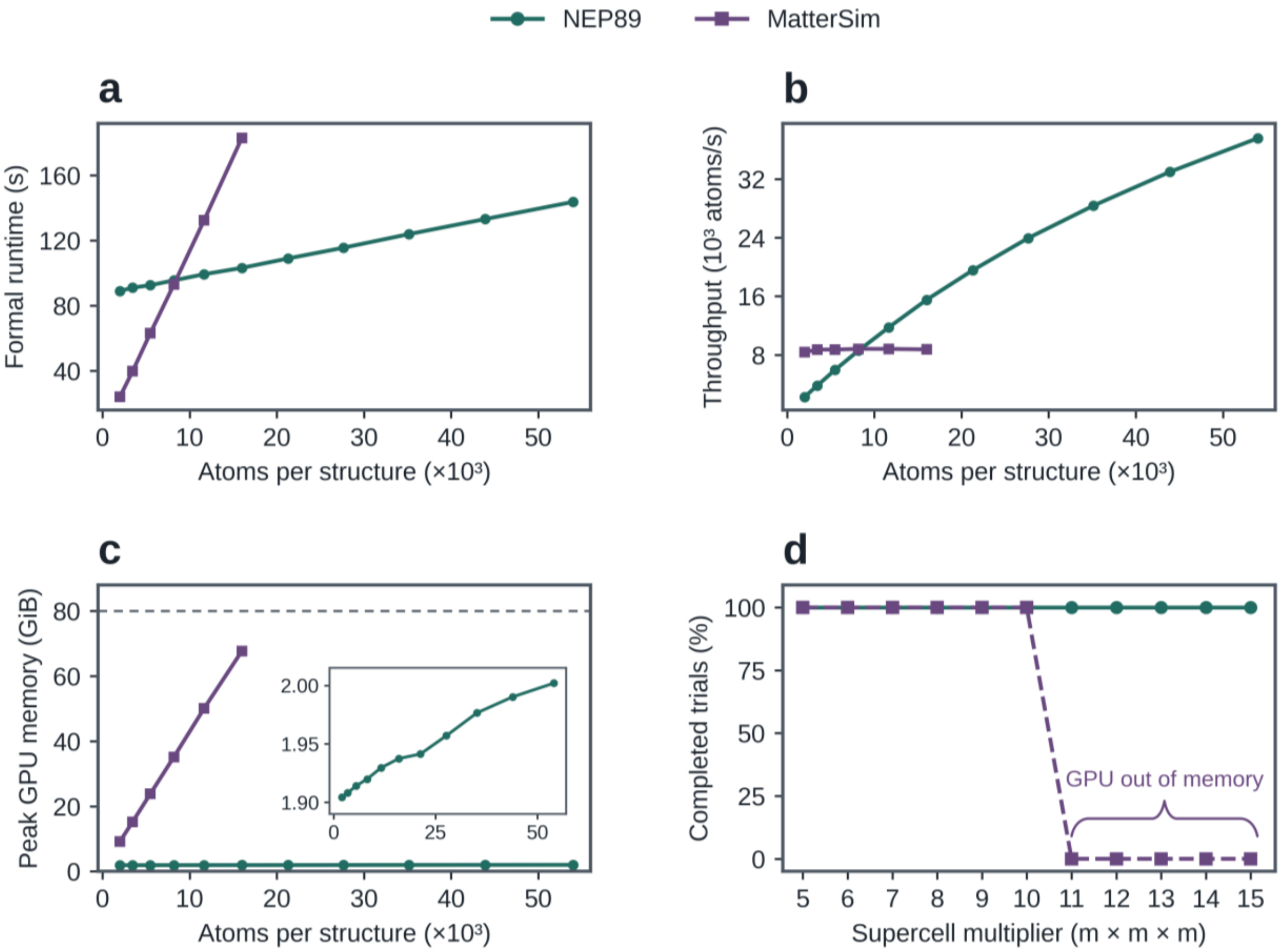

**Figure 8 | Computational performance for $Nb_7Ti_9$ supercells on an NVIDIA A100 80 GB PCIe GPU.** Workloads comprise 100 identical periodic structures evaluated sequentially for total energy, Cartesian forces, and cell stresses across five independent trials. a, Formal calculation runtime for 100 structures. b, Atomic throughput in atoms per second. c, Peak GPU memory usage sampled with nvidia-smi during formal computation; the dashed line marks the GPU's 80 GiB hardware capacity. d, Proportion of trials completed successfully. MatterSim encounters CUDA out-of-memory errors for supercells of 11 × 11 × 11 and larger; NEP89 achieves a 100% completion rate across all tested scales up to 54,000 atoms per structure.

# 4 Discussion

## 4.1 Native Fine-Tuning Reduces Static Errors for Both Potentials While Preserving Relative Error Rankings

In the random OQMD benchmark, base MatterSim achieves lower mean absolute errors (MAEs) in total energy, atomic forces, and cell stresses than base NEP89, alongside reduced structural RMSD and volume deviations following variable-cell relaxation. This baseline comparison shows lower static and relaxation errors for base MatterSim on a random sample of OQMD crystals, consistent with its strong performance reported for phonons, elastic properties, and ion transport [24–27], whereas NEP89 was designed to combine competitive accuracy with high computational efficiency [20]. However, a base model's overall performance across random database samples does not fully characterize its optimization fidelity or property accuracy when adapted to specialized crystal classes, necessitating targeted fine-tuning across distinct material systems.

Across the five fine-tuning suites, supervised error metrics (energy, Cartesian forces, and virial stresses where labeled) decrease consistently for both architectures, yet the magnitude of improvement depends strongly on the specific material system and the target observable. For NEP89, relative reductions in MAE range from 11. 4% for cell stress in oxide perovskites to 98.6% for total energy in Nb–Ta–Ti–Hf refractory alloys. For MatterSim, improvements range from 7.1% for cell stress in halide perovskites to 98.6% for total energy in bcc high-entropy alloys. These wide-ranging gains show that the efficacy of fine-tuning depends jointly on the material class and the target property, reflecting how effectively each model adapts to the bonding characteristics and force distributions of a given chemical domain. The magnitude of the gains is in line with the large error reductions reported for fine-tuned foundation potentials in other material classes [26,35,36], and recent work on forgetting-aware fine-tuning and cross-domain transfer shows that the outcome of adaptation depends on how the target domain relates to the pretraining data [37,55].

With respect to reference-structure property prediction, the two potentials exhibit a consistent relative error ranking following fine-tuning. Across all 14 comparable material-system and target-property combinations evaluated in this study, fine-tuned MatterSim records lower mean absolute errors than fine-tuned NEP89. It yields lower energy, force, and stress MAEs across lithium-battery-related materials, halide perovskites, oxide perovskites, and bcc high-entropy alloys, as well as lower energy and force MAEs across Nb–Ta–Ti–Hf refractory alloys. Because NEP89 and MatterSim incorporate distinct foundational pretraining corpora, loss formulations, and optimization pipelines, these evaluations capture the integrated performance of each released model alongside its native fine-tuning protocol.

## 4.2 Reduced Reference-Structure Errors Do Not Guarantee Smaller Relaxation Drift

A central objective when testing machine-learning potentials is determining whether a model preserves known DFT-relaxed structures during geometric optimization. Both base potentials exhibited nonzero mean relaxation drift in the randomly sampled OQMD benchmark: base NEP89 and base MatterSim yielded mean atomic RMSDs of 0.112 and 0.075 Å, and mean cell-volume errors of 6.85% and 4.95%, respectively. When evaluating targeted fine-tuning across specialized material classes, this decoupling between static prediction accuracy and relaxation stability became even more pronounced. Although fine-tuning systematically lowered single-point energy, force, and stress MAEs across all target systems on frozen reference configurations (Section 3.2), it did not consistently lead to smaller geometric displacements after variable-cell relaxation (Figure 7 and Table 3). In lithium-battery-related materials and halide perovskites, the post-relaxation mean RMSD and cell-volume error increased for both fine-tuned models relative to their base counterparts. In oxide perovskites, fine-tuning NEP89 worsened both displacement metrics, whereas fine-tuning MatterSim reduced volume error but slightly increased atomic RMSD. Only in the Nb–Ta–Ti–Hf metallic alloys did fine-tuning reduce mean RMSD and volume error for both potentials, and even there the mean cell-length and cell-angle errors and the NEP89 RMSD P95 increased (Table 3). The upper tail of the static stress errors shows the same decoupling: although fine-tuning lowered the NEP89 stress MAE in halide and oxide perovskites, its stress P95 rose from 2.522 to 3.035 GPa and from 5.246 to 5.431 GPa, respectively (Table 2). Across the evaluated functional crystal classes, training a potential to predict static DFT forces more accurately did not bring the relaxed endpoints closer to the DFT reference structures. Related decoupling between single-point accuracy and simulation outcomes has been reported for molecular-dynamics stability [32], for relaxed structures after trajectory-level fine-tuning [34], and for the structural exploration of supported nanoparticles [56].

This discrepancy follows from the operational difference between static property evaluation and iterative structural relaxation. A static benchmark measures deviations of the predicted energies, forces, and stresses at fixed reference geometries. Variable-cell relaxation instead follows the force and stress fields of the model: any residual force or stress on the reference configuration displaces the atoms and lattice vectors until all components fall below the convergence threshold. The endpoint is therefore the nearest local minimum of the model PES, whose position depends on the directions of the residual forces and stresses, on the curvature of the model PES around the reference, which is systematically underestimated in many universal potentials [33], and on the coupling between internal coordinates and cell strain. A small residual stress acting on a soft lattice mode can produce a large volume change, whereas a larger force error along a stiff mode may cause little displacement. Static MAE metrics weight these errors equally and cannot predict the cumulative geometric drift that accumulates during optimization. Fine-tuning constrains the PES mainly at the sampled training configurations, here DFT configurations from OQMD relaxation chains, so the location of the model minimum can shift even when pointwise errors decrease.

Composition-resolved analyses in Section 3.4 support this interpretation for both models. In halide perovskites, although fine-tuning reduced static property MAEs across the full dataset, the mean volume error of the 97 fluorine-containing structures increased to 19.15% for NEP89 and 16.40% for MatterSim, driving the system-wide volume drift for both potentials. In oxide perovskites, the two fine-tuned models exhibited distinct, compositionally driven response patterns: for NEP89, post-relaxation RMSD and volume errors increased across both ternary (RMSD rising from 0.065 to 0.098 Å; volume error from 9.58% to 11.09%) and quaternary subsets (RMSD rising from 0.081 to 0.103 Å; volume error from 2.67% to 3.96%). For MatterSim, fine-tuning reduced the mean volume error of ternary oxides from 8.44% to 7.48%, while mean RMSD increased slightly from 0.0599 to 0.0602 Å. For quaternary oxides, mean RMSD increased from 0.054 to 0.068 Å, while mean volume error changed from 4.39% to 4.48%. These subset evaluations show that relaxation benchmarks reveal residual forces and anisotropic cell responses that aggregate single-point metrics do not capture. Evaluating post-relaxation endpoints against reference structures therefore provides an independent criterion for selecting fine-tuning checkpoints and validating potentials for structure-dependent simulations; a relaxation-drift score on a validation subset can be added directly to checkpoint selection, in line with trajectory-aware fine-tuning strategies [34].

## 4.3 Initial Configuration Alters Relaxed Endpoints for a Distinct Minority of Structures

Evaluating structural relaxation initiated from terminal DFT-relaxed configurations characterizes local drift in the immediate vicinity of known DFT-relaxed structures. In practical discovery workflows, however, atomistic optimizations may start from unrelaxed initial structures with varying degrees of atomic and lattice deviation from their DFT-relaxed references. To determine whether navigating the full relaxation pathway alters optimization outcomes, variable-cell relaxations were conducted across the 9,989 randomly sampled OQMD structures starting from the unrelaxed configurations originally submitted to DFT (Section 3.1 and Figure 3). On the common set of 9,986 structures successfully aligned for both models under both starting conditions, starting from unrelaxed configurations slightly increased mean atomic RMSD from 0.112 to 0.121 Å for NEP89 and from 0.075 to 0.088 Å for MatterSim, compared with relaxations initialized from DFT-relaxed configurations. Across all 9,989 paired endpoints, mean cell-volume error increased from 6.85% to 6.93% for NEP89 and from 4.95% to 5.25% for MatterSim. For initial structures that require appreciable atomic or lattice reorganization, model errors may accumulate along the relaxation pathway and contribute to the larger mean endpoint deviations.

Beyond measuring deviations relative to DFT references, assessing whether optimization from disparate starting configurations converges to the same structural minimum tests the internal pathway consistency of each potential. When comparing the two relaxed endpoints reached by the same model initialized from unrelaxed input configurations versus DFT-relaxed structures under standardized StructureMatcher criteria (Section 2.5.3), both potentials achieved structural equivalence across approximately 95% of the 9,989 evaluable OQMD structures (95.25% for NEP89 and 95.90% for MatterSim; Figure 3c). Conversely, a distinct minority of 4.75% (474 structures) for NEP89 and 4.10% (410 structures) for MatterSim reached non-equivalent endpoints, with 200 structures exhibiting starting-point sensitivity across both models.

The structural-equivalence rate of approximately 95% for each potential indicates that, for most structures, both starting points relax into the same basin of the model PES under the prescribed optimization protocol. For the 4% to 5% non-equivalent fraction, the overlap between the two models is far larger than expected by chance: if the 474 NEP89 and 410 MatterSim cases were distributed independently among the 9,989 structures, about 19.5 shared cases would be expected, whereas 200 are observed, an approximately tenfold enrichment. These 200 structures constitute 42% of the NEP89 and 49% of the MatterSim non-equivalent sets, indicating that a substantial part of the starting-point sensitivity is a property of the structures themselves, consistent with landscape features shared by both models, such as competing local energy minima or flat energy basins in which the optimizer can terminate at different points. The structures sensitive exclusively in NEP89 (274 cases) or MatterSim (210 cases) reflect model-specific differences in the force and stress fields and in the coupling between atomic displacements and unit-cell strains. Starting-point sensitivity therefore arises from both the intrinsic energy landscape of the crystal and the representation of each model, and a single relaxation trajectory cannot guarantee convergence to the reference minimum for these challenging structures. Relaxations from more than one starting point, as routinely used in global structure search [29], provide a practical check for such cases.

## 4.4 Composition-Resolved Analysis Uncovers Systematic Errors Masked by Dataset-Wide Averages

Partitioning evaluation benchmarks into compositional subsets reveals localized error concentrations that remain obscured when reporting only system-wide averages. Among lithium-battery-related materials, transition-metal-bearing Li–O configurations form the largest cohort (584 structures); although fine-tuning reduced static property-prediction errors on these structures, their post-relaxation volume errors increased from 2.98% to 12.25% for NEP89 and from 6.99% to 11.68% for MatterSim, identifying this subset as the primary contributor to the system-wide volume drift (Section 3.4). Weighted by its share of the test set (584 of 1,251 structures), this subset contributes about 4.3 percentage points to the overall NEP89 increase of 4.0 points, which is partly offset by the decrease in other lithium compounds, and about 2.2 of the overall 2.2-point increase for MatterSim. In contrast, the transition-metal-free Li–O cohort (54 structures) exhibited persistently elevated energy and stress errors across both models, with energy MAEs reaching 0.129 eV/atom for NEP89 and 0.061 eV/atom for MatterSim, alongside stress MAEs exceeding 1.1 GPa; for MatterSim, fine-tuning even increased the energy MAE of this subset from 0.038 to 0.061 eV/atom, showing that system-wide improvements can coexist with subset-level regressions. A corresponding compositional disparity occurs in halide perovskites: while chlorine-, bromine-, and iodine-containing phases achieved low prediction errors (MatterSim stress MAEs remaining below 0.12 GPa), the 97 fluorine-containing structures showed the largest errors, with stress MAEs reaching 1.711 GPa for NEP89 and 1.332 GPa for MatterSim, and mean relaxed volume errors expanding to 19.15% and 16.40%, respectively. In metallic alloys, dataset-wide averages similarly conceal sharp error variations across elemental tiers: in bcc high-entropy alloys, stress and force errors vary across compositional tiers, with NEP89 stress MAEs reaching 1.091 GPa in six-component alloys and force MAEs reaching 0.318 eV/Å in eight-component alloys (compared to 0.300 GPa and 0.128 eV/Å for MatterSim); similarly, in Nb–Ta–Ti–Hf refractory alloys, atomic-force errors escalate monotonically across both potentials, rising from near-zero baseline levels on unary structures to 0.131 eV/Å for NEP89 and 0.052 eV/Å for MatterSim on quaternary alloys.

These composition-resolved patterns demonstrate that evaluating machine learning potentials solely through system-wide averages conceals substantial variations in domain suitability. Even after extensive pretraining and targeted fine-tuning, both potentials share challenging regimes in fluorine-containing perovskites, Li–O subsets (transition-metal-free Li–O for static errors and transition-metal-bearing Li–O for relaxed volume drift), and multicomponent refractory alloys. These localized disparities show that model fidelity depends on composition, target property, and simulation task, in line with the pronounced domain dependence reported in broad assessments of universal potentials [30,31], and they identify the subsets where additional training data or active learning would be most effective. Consequently, defining the operational boundaries and transferability of machine learning potentials requires multi-dimensional reporting that simultaneously specifies material composition, target observable, and simulation task.

## 4.5 The Two Models Exhibit Complementary Advantages in Computational Throughput and System Size

Evaluating computational throughput across $Nb_7Ti_9$ supercells on an NVIDIA A100 GPU reveals distinct, scale-dependent operational regimes for NEP89 and MatterSim (Figure 8 and Section 3.5). For small-to-medium systems spanning 2,000 to 8,192 atoms per structure, MatterSim has shorter runtimes, achieving speedups of 3.72× to 1.03× over NEP89. However, while MatterSim's execution time scales nearly linearly with total atom count, the NEP89 runtime remains nearly flat over these sizes, closing the performance gap as system size increases. This behavior is consistent with the GPU implementation of NEP in GPUMD [41,42], in which descriptor evaluation scales linearly with the number of atoms and is parallelized over atoms, so the GPU becomes fully utilized only when systems reach thousands to tens of thousands of atoms. A speed crossover occurs between 8,192 and 11,664 atoms: beyond this threshold, NEP89 achieves shorter runtimes and higher atomic throughput than MatterSim ($1.33\times$ faster at 11,664 atoms and $1.77\times$ faster at 16,000 atoms) and atomic throughput. Whereas MatterSim's throughput plateaus at approximately $8.36 \times 10^3$ to $8.82 \times 10^3$ atoms/s across operable sizes, NEP89's throughput scales continuously, increasing from $2.25 \times 10^3$ to $3.76 \times 10^4$ atoms/s as structure size increases.

GPU memory allocation establishes distinct operational boundaries for the two potentials. MatterSim's peak memory usage escalates steeply from 9.17 GiB at 2,000 atoms to 67.69 GiB at 16,000 atoms, encountering CUDA out-of-memory errors during warm-up at 21,296 atoms and precluding execution for all larger scales up to 54,000 atoms. In contrast, NEP89 maintains a near-constant memory footprint of 1.90 to 2.00 GiB across all evaluated scales, completing all workloads up to 54,000 atoms per structure. These scaling differences define complementary deployment roles: MatterSim is well suited to high-throughput screening and property prediction for cells up to the 8,192 atoms tested here, where its higher accuracy and shorter runtime coincide, whereas NEP89 offers a memory-efficient option for large-scale atomistic simulations, such as studies of dislocations, grain boundaries, and fracture that require tens of thousands of atoms or more [40,45]. The present measurements used single-point evaluations of periodic crystals on one GPU; multi-GPU parallelization, molecular-dynamics workloads, and other MatterSim releases can shift these boundaries. Recent efficiency benchmarks likewise report that inference cost differs by orders of magnitude among universal potentials and must be weighed together with accuracy [38,39].

# 5 Conclusions

This work benchmarked NEP89 and MatterSim on randomly sampled OQMD structures and five target material systems under a common protocol that combines property prediction, native fine-tuning, variable-cell relaxation, starting-point consistency, composition-resolved analysis, and GPU computational cost, to inform application-specific model selection. Four main findings emerge. First, fine-tuning reduced the mean errors of energies, atomic forces, and, where DFT labels were available, stresses on fixed reference configurations for both models in every target system, and fine-tuned MatterSim recorded lower mean property-prediction errors in all 14 comparable material–property combinations. Second, these reductions were not uniformly accompanied by smaller structural deviations after variable-cell relaxation: in lithium-battery-related materials and halide perovskites, fine-tuning increased the mean atomic RMSD and volume error for both models, whereas in the Nb–Ta–Ti–Hf alloys mean volume error decreased for both models, and mean RMSD decreased by 0.0155 Å for MatterSim and 0.0013 Å for NEP89. Static accuracy and relaxation fidelity are therefore distinct properties of a fine-tuned checkpoint and need to be validated separately. Third, under the prescribed matching criteria, each base model produced structurally equivalent endpoints from DFT-relaxed and unrelaxed starting configurations for approximately 95% of the evaluated OQMD structures, and the 200 structures showing starting-point sensitivity in both models, about ten times more than expected for independent failures, point to landscape features intrinsic to these structures. Composition-resolved analysis further identified elevated errors in F-containing perovskites, property-dependent differences between Li–O subsets, and increasing force errors with the number of constituent elements in the evaluated Nb–Ta–Ti–Hf alloys, adding chemical specificity to the material-system averages. Fourth, the two models offer complementary computational regimes: on the NVIDIA A100 80 GB PCIe GPU, MatterSim had shorter runtimes for the tested $Nb_7Ti_9$ supercells containing 2,000–8,192 atoms per structure, whereas NEP89 was faster at 11,664 and 16,000 atoms, used about 2 GiB of GPU memory throughout the tested range, and successfully completed evaluations up to 54,000 atoms per structure, beyond the 21,296-atom size at which MatterSim exceeded the available memory. Together, these results provide the materials-modeling community with an empirical basis for selecting foundation potentials and fine-tuning checkpoints according to the intended composition, simulation task, and system size, balancing prediction accuracy and relaxation behavior with runtime, memory usage, and feasible structure size. The joint protocol is model-agnostic and can be applied directly to other universal potentials and fine-tuning strategies, so that fine-tuned checkpoints are validated on the relaxation tasks and chemical subsets in which they will be deployed.

## Data and Code Availability

All data supporting the findings of this study are available within the paper and its Supplementary Information. The random OQMD benchmark structures and the lithium-battery-related, halide perovskite, and oxide perovskite datasets were curated from the Open Quantum Materials Database (OQMD; https://oqmd.org). The bcc high-entropy alloy configurations were obtained from the public HEA25 repository, and the Nb–Ta–Ti–Hf refractory alloy dataset was obtained from the public repository of Wang et al. [45]. The pretrained NEP89-20250409 and MatterSim-v1.0.0-5M checkpoints are publicly distributed via the GPUMD/NEP and Microsoft MatterSim repositories [42,43]. The analysis scripts, structure-matching workflows, and benchmark configuration files used to reproduce all results will be made publicly available at Github.

# CRediT authorship contribution statement

**J.T.:** Writing – original draft, Investigation, Coding, Methodology, Data curation. **R.S.:** Resources. **J.L.:** Conceptualization, Investigation, Methodology, Data curation, Supervision, Resources, Writing - review & editing.

# Acknowledgements

This work was supported by the National Natural Science Foundation of China (no. 52003289), the Youth Innovation Promotion Association of the Chinese Academy of Sciences (no. 2021363), and the Science and Technology Innovative Top-Notch Young Talents in the Guangdong Special Support Program (no. 2021TQ06C108).

# Competing interests

The authors declare no competing interests.

# Supplementary Information

# Chemistry and System Size Determine the Deployment of Fine-Tuned NEP89 and MatterSim Potentials

Jiayu Tang [a,b,c], Rong Sun [a,c], Jibao Lu [a,c*]

[a] Shenzhen Institutes of Advanced Technology, Chinese Academy of Sciences, Shenzhen 518055, China

[b] Southern University of Science and Technology, Shenzhen, 518055, China

[c] Shenzhen Institute of Advanced Electronic Materials, Shenzhen Institutes of Advanced Technology, Chinese Academy of Sciences, Shenzhen, 518103, China

[*] Corresponding Author: jibao.lu@siat.ac.cn

This Supplementary Information provides computational details for the random OQMD benchmark and the five target material systems, including model configurations and the structure-optimization and structure-matching procedures, together with supplementary tables and figures. Table S6 summarizes five independent performance trials on 5×5×5 to 15×15×15 supercells and supports the comparisons of throughput, GPU memory usage and operable system size in the main text.

Contents: S1 Data sources and OQMD calculation lineages; S2 Model fine-tuning and configuration; S3 Variable-cell optimization; S4 Structure matching; S5 Error statistics; S6 Supercell performance benchmarks; S7 Supplementary tables; S8 Supplementary figures.

Cross-references to the main text: Section 2.2 and Section 2.5.3 refer to Section S1, Tables S1 and S2, and Figure S9 for dataset screening, OQMD lineage reconstruction, and elemental compositions; Section 2.3 refers to Section S2 and Table S4 for fine-tuning settings and hyperparameters; Section 2.5.1 refers to Section S3 for variable-cell optimization and convergence checks and to Section S4 for periodic structure matching; Section 2.7 refers to Section S6 and Table S6 for supercell GPU benchmarks; Section 3.1 refers to Sections S1 and S4, Table S3, and Figures S1–S3 for random OQMD baseline statistics and tiered matching; Section 3.2 and Table 2 refer to Section S5 and Table S5 for bootstrap definitions and relative error reductions; Section 3.3 refers to Figure S4 for Nb–Ta–Ti–Hf predicted stresses and Figure S8 for cell-length and cell-angle errors; and Section 3.4 refers to Figures S5–S8 for composition-resolved error analyses.

## S1 Data Sources and OQMD Calculation Lineages

In the random OQMD benchmark, each sample consists of the unrelaxed input structure and the terminal DFT configuration from the same calculation lineage. Using the input and output structure IDs of each calculation, we traced the origin and destination of each structure and grouped connected calculations into a single lineage. For lineages with a unique unrelaxed input and a unique endpoint, the two structures were paired, and the lineage ID (lineage_id), unrelaxed input structure ID (root_input_id), terminal DFT structure ID (terminal_dft_id) and the corresponding structure files were stored. The calculation chains were rebuilt from the input and output structure IDs of each calculation. A structure that never appears as a calculation output is a starting point, and a structure that is not used by any later calculation is an endpoint. Only chains that run from a single starting point to a single endpoint were retained; chains containing branches, merges, cycles or redundant links were excluded. In each retained chain, the number of links is one less than the number of structures. We then checked whether the DFT calculation at the end of each chain was flagged as converged. The terminal record may be a relaxation or a static calculation performed after relaxation. An unrelaxed input and its terminal configuration were paired only when the terminal calculation was flagged as converged and both structures contained the same total number of atoms and the same set of elements.

From the 1,039,133 eligible lineages, 10,000 were drawn with random seed 20260703. The sampled lineage IDs, unrelaxed input structure IDs and terminal DFT structure IDs contain no duplicates. Sample counts and exclusion reasons at each screening and sampling stage are listed in Table S2. After removal of 11 single-atom pairs, 9,989 pairs were retained for evaluation. Structure-level RMSD comparisons across both models and both starting points use the 9,986 structures matched under all four runs, whereas cell-volume comparisons use all 9,989 evaluable pairs (detailed in Section S4.1).

For the three OQMD-derived target systems, the training and validation sets consist of converged DFT configurations from relaxation chains, and the test sets contain only the terminal DFT configurations of these chains. The test sets for lithium-battery-related materials, halide perovskites and oxide perovskites contain 1,251, 296 and 620 configurations, respectively. The base and fine-tuned NEP89 and MatterSim models are evaluated on the same test sets. The bcc HEA25 dataset provides DFT single-point labels on perturbed configurations and is used only for property-prediction evaluation. The Nb–Ta–Ti–Hf test set contains 649 configurations with DFT energy and atomic-force labels. Of these, the 201 configurations with a maximum DFT atomic force not exceeding 0.05 eV/Å form the low-residual-force reference subset used for structure-relaxation evaluation. Over these 201 configurations, the per-configuration maximum atomic force has a mean, median, 95th percentile and maximum of 0.004423, 0.0009832, 0.01636 and 0.02456 eV/Å, respectively, and 167 configurations have a maximum atomic force not exceeding 0.01 eV/Å.

## S2 Model Fine-Tuning and Configuration

For each target system, NEP89-20250409 and MatterSim-v1.0.0-5M were fine-tuned as base models, and checkpoints were selected on the validation set of that system. The two models use different optimization methods and loss functions, and each validation score is used for checkpoint selection only within its own fine-tuning workflow. Fine-tuning settings and the selected checkpoints are listed in Table S4.

For NEP89, a selection score $Q$ is computed from the component RMSEs of energy, force and virial on the validation set, and the checkpoint with the lowest $Q$ is selected. For systems with virial labels, $\mathrm{Q} = \mathrm{RMSE(E)} + \mathrm{RMSE(F)} + 0.1\,\mathrm{RMSE(virial)}$ ; for Nb–Ta–Ti–Hf, $\mathrm{Q} = \mathrm{RMSE(E)} + \mathrm{RMSE(F)}$. Because the component RMSEs have different units, $Q$ is an empirical score for comparing checkpoints within the same system. The selected checkpoints for the five systems correspond to generations 46,800, 45,300, 4,500, 42,100 and 49,900, respectively (Table S4 and Figure 1 of the main text).

MatterSim uses a Huber loss with threshold $\delta = 0.01$ . For a prediction residual $r$, the loss is defined as:

$$
\mathrm{h}_{\delta}(\mathrm{r}) = \begin{cases} \dfrac{r^2}{2}, & |\mathrm{r}| \le \delta \\ \delta\left(|\mathrm{r}| - \dfrac{\delta}{2}\right), & |\mathrm{r}| > \delta \end{cases}
$$

The energy loss is based on per-atom energy residuals, the force loss on the Cartesian components of the atomic forces, and the stress loss on the components of the full $3 \times 3$ stress tensor converted to GPa. Each loss term is averaged within the batch, and the terms are then summed with their weights. For systems with stress labels, the total loss is $L = L(E) + L(F) + 0.1L(\sigma)$. Because Nb–Ta–Ti–Hf lacks stress labels, the total loss is $L = L(E) + L(F)$.

NEP89 was fine-tuned with the native GPUMD/NEP workflow, using nep89_20250409.txt as the training input and nep89_20250409.restart to restart training. The model covers 89 elements, with the fixed parameters version = 4, zbl = 2, cutoff = 6 5 Å, n_max = 4 4, basis_size = 8 8, l_max = 4 2 1 and neuron = 80. Here, cutoff sets the two-body and three-body cutoff radii, n_max and basis_size control the radial expansion, l_max controls the angular expansion, and neuron sets the number of neurons in the hidden layer.

The NEP89 training parameters were $\lambda_1 = 0$, $\lambda_e = 1$, $\lambda f = 1$, $\lambda v = 0.1$, batch = 5000, population = 50, save_potential = 100 0 1 and generation = 50000. The parameters lambda_e, lambda_f and lambda_v are the loss weights for energy, force and virial, and lambda_1 is the L1 regularization weight. The training batch size was 5,000, the evolutionary population contained 50 candidate potentials, training ran for at most 50,000 generations, and a potential file was saved every 100 generations. The checkpoints adopted for lithium-battery-related materials, halide perovskites, oxide perovskites, bcc HEA25 and Nb–Ta–Ti–Hf correspond to generations 46,800, 45,300, 4,500, 42,100 and 49,900, respectively.

For MatterSim fine-tuning, the batch size was 16, the initial learning rate was $2 \times 10^{-4}$, and training ran for at most 1,000 epochs. The two-body cutoff radius was 5.0 Å and the three-body cutoff radius was 4.0 Å. The script loads the base-model parameters, reinitializes the training state and sets re_normalize = False. The random seeds of Python, NumPy and PyTorch were all set to 42, and the scheduler parameter step_size passed to the underlying trainer was set to 10. The checkpoint with the lowest validation loss was saved as best_model.pth. Training was stopped early if the validation loss did not decrease for 10 consecutive epochs.

## S3 Variable-Cell Structure Optimization and Convergence Checks

Both NEP89 and MatterSim use the BFGS optimizer in ASE for variable-cell relaxation. FrechetCellFilter combines the atomic coordinates and the cell deformation in a single optimization, with the convergence criterion set to $f_{max} = 0.01\ \mathrm{eV/Å}$. In the OQMD benchmark, the first optimization round from both the unrelaxed input and the DFT reference structure is capped at 500 steps; configurations that reach this cap without converging are relaxed further from the last saved configuration.

NEP89 computes energies, atomic forces and stresses with calorine-cpu, whereas MatterSim obtains these quantities through its CUDA calculator. Each configuration is optimized independently, and the final structure, the convergence flag and the corresponding structural metrics are saved. For relaxations started from the DFT reference structures, stresses were recomputed with the corresponding model on the 9,989 endpoints of each model. The residual stress of each configuration is represented by the maximum absolute value of the six independent stress components. The 95th percentiles are 0.0926 GPa for NEP89 and 0.0917 GPa for MatterSim, and the fractions of configurations with a residual stress not exceeding 0.1 GPa are 96.33% and 96.54%, respectively.

## S4 Periodic Structure Matching and Endpoint Equivalence

### S4.1 Continuous Structural Errors Relative to DFT References

Periodic correspondences between atoms of the same element were established with the StructureMatcher module in pymatgen. Matching was first attempted with ltol = 0.3, stol = 0.5 and angle_tol = 10°. If this failed, the tolerances were relaxed to ltol = 1.0, stol = 2.0 and angle_tol =

35°. Both tiers use primitive_cell = False, scale = False, attempt_supercell = False and allow_subset = False, and the result from the first successful tier is adopted. The two-tier matching establishes the atomic correspondence needed to compute continuous structural errors; structural equivalence is determined separately using the criteria in Section S4.2.

During matching, StructureMatcher performs Niggli reduction of the lattices and accounts for equivalent lattice representations, periodic translations and permutations among atoms of the same element. After a successful match, the two sets of lattice parameters (cell lengths and angles) used in that match are averaged term by term to construct an average lattice on which displacements are computed. After removal of the global translation, the atomic RMSD is defined as the root mean square of the Cartesian displacement magnitudes between corresponding atoms on this average lattice:

$$\mathrm{RMSD} = \sqrt{\frac{1}{N}\sum_{i=1}^{N}|\Delta r_i|^2}$$

where $N$ is the number of atoms and $\Delta r_i$ is the Cartesian displacement on the average lattice of matched atom pair $i$ after removal of the global translation, in Å. Multiplying the normalized RMS displacement returned by the matcher by the characteristic length $\left(V_{\mathrm{avg}}/N\right)^{1/3}$ gives the RMSD in Å, where $V_{\mathrm{avg}}$ is the volume of the average lattice used in the successful match. If both tiers fail or the matching times out, the RMSD of that pair is recorded as missing and excluded from the RMSD statistics.

In the random OQMD benchmark, RMSD comparisons of the model endpoints with the DFT reference structures use the 9,986 common samples for which the endpoints from both models and both starting points were matched successfully. Cell-length, cell-angle and volume errors are computed directly from the cell parameters, using all 9,989 pairs of model endpoints and DFT reference structures for each set.

Section 2.5.3 of the main text also compares the unrelaxed OQMD input structures with their paired DFT reference structures. With the same two-tier matching, 9,987 of the 9,989 pairs were matched; of these, 79 pairs (0.79%) have an RMSD above 1 Å, and the RMSD of the remaining 2 unmatched pairs is recorded as missing. The absolute relative volume difference, referenced to the cell volume of the DFT structure, is computed for all 9,989 pairs, and 1,888 pairs (18.90%) differ in volume by more than 20%.

The test sets for lithium-battery-related materials, halide perovskites and oxide perovskites contain 1,251, 296 and 620 configurations, respectively. All endpoints from the base and fine-tuned NEP89 and MatterSim models were matched successfully to the corresponding DFT reference structures, so the RMSD and cell errors of each system are computed on the same set of test configurations. Geometric errors for Nb–Ta–Ti–Hf are evaluated on the 201 low-residual-force reference configurations.

The relative cell-length error is:

$$\Delta L = \frac{1}{3}\left(\frac{|a_{\mathrm{model}} - a_{\mathrm{ref}}|}{a_{\mathrm{ref}}} + \frac{|b_{\mathrm{model}} - b_{\mathrm{ref}}|}{b_{\mathrm{ref}}} + \frac{|c_{\mathrm{model}} - c_{\mathrm{ref}}|}{c_{\mathrm{ref}}}\right) \times 100\%$$

The cell-angle error is the mean absolute difference of the three cell angles:

$$\Delta \theta = \frac{|\alpha_{\mathrm{model}} - \alpha_{\mathrm{ref}}| + |\beta_{\mathrm{model}} - \beta_{\mathrm{ref}}| + |\gamma_{\mathrm{model}} - \gamma_{\mathrm{ref}}|}{3}$$

The relative cell-volume error is:

$$\Delta V = \frac{|V_{\mathrm{model}} - V_{\mathrm{ref}}|}{V_{\mathrm{ref}}} \times 100\%$$

## S4.2 Structural Equivalence of Endpoints Relaxed by the Same Model from Two Starting Points

For each sample in the random OQMD benchmark, the two relaxed endpoints obtained by the same model from the unrelaxed input structure and from the paired DFT reference structure are compared. The relaxation convergence threshold is 0.01 eV/Å. Before matching, the atomic coordinates and cell parameters of both endpoints are checked to be finite, and StructureMatcher.fit() is then used to determine whether the two endpoints are equivalent within the given tolerances. The matching parameters are ltol = 0.2, stol = 0.3, angle_tol = 5°, primitive_cell = True, scale = False, attempt_supercell = False and allow_subset = False, and SpeciesComparator is used to compare the species on each site. This test uses matching settings independent of the continuous RMSD calculation in Section S4.1.

During matching, the lattices are Niggli-reduced and converted to primitive cells, and equivalent lattice representations, one-to-one correspondences between atoms of the same species and periodic translations are searched while each lattice keeps its own scale. The parameter stol is a dimensionless site-distance tolerance. Actual site distances are normalized by (Vmatch/Nsites)1/3, where Vmatch is the volume of the average lattice used in the match and Nsites is the number of cell sites involved in the match. Of the 9,989 samples, the two NEP89 endpoints are structurally equivalent for 9,515 pairs and non-equivalent for 474 pairs; for MatterSim, the corresponding numbers are 9,579 and 410. In total, 200 samples are non-equivalent for both models.

## S5 Label Conventions and Statistical Definitions

The NEP89 virial label $W$ and the MatterSim stress label $\sigma$ are related by $W = -\sigma V$, where $V$ is the cell volume. Stresses follow the sign convention of positive tension and negative compression, and in Voigt notation the components are ordered as $xx, yy, zz, yz, xz, xy$. Stress units are converted using $1\ \mathrm{eV/Å}^3 = 160.21766208\ \mathrm{GPa}$. After correction, the lattices in the paired data files are identical, and the maximum absolute difference between corresponding components of $W$ and $-\sigma V$ does not exceed $(5.12 \times 10^{-13}\ \mathrm{eV})$. Energies are evaluated directly against the DFT total energies supplied with each dataset.

For each structure containing $N$ atoms, the absolute total-energy error is divided by $N$ to give the per-atom energy error. The force and stress errors are the mean absolute errors over all $3N$ Cartesian force components and over the six independent stress components, respectively. The test-set MAE is the equally weighted mean of the structure-level errors, and P95 is the 95th percentile of the corresponding distribution of structure-level errors. All structures carry equal weight in the statistics regardless of atom count. Because Nb–Ta–Ti–Hf lacks DFT stress labels, property errors for this system include only energy and force. Relative cell-length and cell-volume errors are reported in percent, cell-angle errors in degrees (°), and atomic RMSD in Å.

The relative error reduction in Table S5 is $100\% \times (\mathrm{MAE}_{\text{base}} - \mathrm{MAE}_{\text{fine-tuned}})/\mathrm{MAE}_{\text{base}}$. Compositional groups are defined by lithium-compound class, halogen species, number of components in the oxides, number of elements in bcc HEA25 and number of components in Nb–Ta–Ti–Hf. Property-prediction errors of the compositional groups are shown in Figures S5 and S6, and post-relaxation geometric deviations in Figures S7 and S8. Only compositional groups with at least five configurations are shown. Group sizes are counted on the final test structures: the transition-metal-containing Li–O, transition-metal-free Li–O, fluorine-containing halide perovskite, ternary oxide and quaternary oxide groups contain 584, 54, 97, 192 and 428 configurations, respectively.

Non-parametric bootstrap resampling was performed at the structure level with 1,000 resamples and random seed 20261015. For each metric, structures were drawn with replacement from its set of valid structures, with the same number as the original set, and the equally weighted structure mean and P95 were recomputed. The 2.5th and 97.5th percentiles of each resampled distribution give the lower and upper bounds of the 95% confidence interval. When mean errors are compared between models, or for the same model before and after fine-tuning, the two errors of each structure are first differenced, and the per-structure differences are resampled to preserve the pairing. For the random OQMD benchmark, bootstrap resampling of atomic RMSD uses the 9,986 consistently matched structures (Section S4.1), whereas all other metrics use all 9,989 pairs.

## S6 Supercell Performance Benchmarks

A 16-atom periodic $Nb_7Ti_9$ structure was used as the parent cell to build $n×n×n$ supercells with $n = 5, …, 15$, each containing $16n^3$ atoms. Each formal run processes 100 identical structures sequentially. These 100 structures form a sequential workload and are not processed by the model as a single batch. NEP89 uses the Nb–Ta–Ti–Hf potential nep_gen49900.txt and calls GPUMD through Calorine GPUNEP; MatterSim uses best_model.pth for the same system. Each system size was repeated independently five times. The two models were run sequentially, each in a separate Python process, on the same NVIDIA A100 80 GB PCIe GPU with an allocation of 14 CPU cores. NEP89 ran first in odd-numbered trials and MatterSim ran first in even-numbered trials. The recorded environment was Python 3.10.16 with 81,920 MiB of total GPU memory, OMP_NUM_THREADS = 14, MKL_NUM_THREADS = 1 and OPENBLAS_NUM_THREADS = 1. Before formal timing, input reading, model loading and three warm-up evaluations at the target size were completed. The ASE calculator cache was reset before each structure evaluation so that results for identical geometries were not reused, and the energy, all forces and the six stress components were all required to be finite. Model loading, file reading, warm-up and result output were excluded from the formal time; the overall completion time was recorded separately.

Table S6 lists the median ± IQR of the formal runtimes over the five runs, where $IQR = Q3 − Q1$ and ± denotes dispersion. Structural throughput is $100/t$ and atomic throughput is $100 × 16n^3/t$, where $t$ is the formal runtime (s) for one 100-structure workload. Both throughputs are first computed for each run, and the median over the five runs is reported. Consistent with the per-trial completion rate (out of 100 structures) defined in the main text, every fully completed run achieves 100% per-trial completion; Table S6 reports the aggregate completion rate over all 500 input structures across all five runs alongside the number of fully completed runs. The peak GPU memory of each run is the maximum device memory usage sampled by nvidia-smi during the formal timing interval. Table S6 reports the median of the five peak values, converted from MiB to GiB by dividing by 1024. MatterSim failed with CUDA out-of-memory (OOM) errors at $11×11×11$ and all larger supercells.

## S7 Supplementary Tables

**Table S1.** Training, validation and test set sizes and relaxation reference configurations for the random OQMD benchmark and the five target material systems.

| System/dataset | Training | Validation | Test | Relaxation reference |
| --- | --- | --- | --- | --- |
| Random OQMD | N/A | N/A | 9,989 pairs | Paired DFT-relaxed structures |
| Lithium-battery-related materials | 12,724 | 1,604 | 1,251 | Terminal DFT structures |
| Halide perovskites | 2,433 | 305 | 296 | Terminal DFT structures |
| Oxide perovskites | 5,785 | 742 | 620 | Terminal DFT structures |
| bcc HEA25 | 2,847 | 356 | 356 | Not evaluated for relaxation |
| Nb–Ta–Ti–Hf | 5,260 | 584 | 649 | 201 low-residual-force configurations |

**Table S2.** Screening and exclusion statistics for paired random OQMD candidates at the candidate-screening, random-sampling and final-evaluation stages.

| Screening outcome or exclusion reason | Count |
| --- | --- |
| Lineage without a unique endpoint | 255,576 |
| Atom count changed between paired structures | 434,221 |
| Terminal calculation not converged or convergence status unknown | 220,481 |
| Outside the atom-count range | 15 |
| Element set changed between paired structures | 187 |
| Total excluded | 910,480 |
| Eligible candidates | 1,039,133 |
| Independent lineages randomly sampled | 10,000 |

| Screening outcome or exclusion reason | Count |
| --- | --- |
| Single-atom structures removed afterwards | 11 |
| Final evaluation samples | 9,989 |

**Table S3.** Single-point property-prediction errors of the two base models on the 9,989 random OQMD evaluation pairs, and geometric deviations relative to the DFT reference structures after relaxation from the two starting points.

| Metric | Valid samples, N | Base NEP89<br>Mean / P95 | Base MatterSim<br>Mean / P95 |
|---|---|---|---|
| Energy error (eV/atom) | 9,989 | 0.46093 / 1.33269 | 0.18529 / 0.93641 |
| Force error (eV/Å) | 9,989 | 0.09377 / 0.30506 | 0.04234 / 0.13652 |
| Stress error (GPa) | 9,989 | 2.26060 / 5.51390 | 0.88525 / 3.15674 |
| RMSD, unrelaxed start (Å) | 9,986 | 0.12138 / 0.61251 | 0.08801 / 0.50548 |
| Volume error, unrelaxed start (%) | 9,989 | 6.93092 / 20.28460 | 5.24919 / 17.61006 |
| RMSD, DFT-relaxed start (Å) | 9,986 | 0.11245 / 0.53536 | 0.07509 / 0.41932 |
| Volume error, DFT-relaxed start (%) | 9,989 | 6.84838 / 19.62904 | 4.95082 / 16.75068 |

**Table S3 (continued).** Structural equivalence of the endpoints obtained by the same model from the unrelaxed input and from the DFT reference structure.

| Model | Denominator | Equivalent | Non-equivalent | Equivalence rate |
|---|---|---|---|---|
| NEP89 | 9,989 | 9,515 | 474 | 95.25% |
| MatterSim | 9,989 | 9,579 | 410 | 95.90% |

Structural equivalence is determined as described in Section S4.2. In total, 200 samples are non-equivalent for both models.

**Table S4.** Fine-tuned NEP89 and MatterSim models and DFT training labels for the five target material systems.

| Material system | NEP89 checkpoint (generation) | MatterSim checkpoint | DFT training labels |
| --- | --- | --- | --- |
| Lithium-battery-related materials | 46,800 | best_model.pth | E, F, virial/σ |
| Halide perovskites | 45,300 | best_model.pth | E, F, virial/σ |
| Oxide perovskites | 4,500 | best_model.pth | E, F, virial/σ |
| bcc HEA25 | 42,100 | best_model.pth | E, F, virial/σ |
| Nb–Ta–Ti–Hf | 49,900 | best_model.pth | E, F |

**Table S4 (continued).** Fine-tuning hyperparameters and validation-based checkpoint-selection rules for NEP89 and MatterSim.

| Parameter | **NEP89** | **MatterSim** |
| --- | --- | --- |
| Base model | NEP89-20250409 | MatterSim-v1.0.0-5M |
| Validation checkpoint-selection score | RMSE(E) + RMSE(F) + 0.1 RMSE(virial) | Huber(E) + Huber(F) + 0.1 Huber(σ) |
| Systems without stress labels | Virial term omitted | Stress term omitted |
| Huber δ | N/A | 0.01 |
| Batch size | 5,000 | 16 |
| Learning rate | N/A (no gradient-based learning rate) | $2\times10^{-4}$ |
| Maximum training length | 50,000 generations | 1,000 epochs |

| Parameter | **NEP89** | **MatterSim** |
| --- | --- | --- |
| Early-stopping patience | N/A; runs for the set number of generations | 10 epochs |
| Random seed | Not specified; GPUMD/NEP default | 42 |
| Cutoff radius | Two-body 6 Å; three-body 5 Å | Default: two-body 5.0 Å; three-body 4.0 Å |

**Table S4 (continued).** Computational settings for single-point property prediction, variable-cell relaxation and supercell performance tests.

| Item | Reference-structure property prediction | Structure optimization | Supercell performance test |
| --- | --- | --- | --- |
| NEP89 implementation | Calorine CPU | Calorine CPU | Calorine GPUNEP / GPUMD |
| MatterSim implementation | CUDA calculator | CUDA calculator | CUDA calculator |
| Optimization algorithm | Single-point E, F, σ | ASE BFGS + FrechetCellFilter | Single-point E, F, σ; no optimization |
| Run parameters | No optimization steps or convergence threshold | fmax = 0.01 eV/Å; first round of 500 steps, continued until convergence if not yet converged | 3 warm-up evaluations; 100 structures; 5 repeats |

**Table S5.** Equally weighted structure-level MAEs of the base and fine-tuned models on the test sets of the five target material systems, and the relative reductions.

| System | Model | Property | Base MAE | Fine-tuned MAE | Reduction (%) |
| --- | --- | --- | --- | --- | --- |
| Lithium-battery-related materials | NEP89 | Energy | 0.273988 | 0.061912 | 77.40 |
| Lithium-battery-related materials | NEP89 | Force | 0.132165 | 0.075906 | 42.57 |
| Lithium-battery-related materials | NEP89 | Stress | 2.310351 | 1.138008 | 50.74 |
| Lithium-battery-related materials | MatterSim | Energy | 0.088345 | 0.032736 | 62.95 |
| Lithium-battery-related materials | MatterSim | Force | 0.071001 | 0.034319 | 51.66 |
| Lithium-battery-related materials | MatterSim | Stress | 0.787513 | 0.502295 | 36.22 |
| Halide perovskites | NEP89 | Energy | 0.132589 | 0.021060 | 84.12 |
| Halide perovskites | NEP89 | Force | 0.060452 | 0.020010 | 66.90 |
| Halide perovskites | NEP89 | Stress | 1.006403 | 0.730683 | 27.40 |
| Halide perovskites | MatterSim | Energy | 0.039317 | 0.010489 | 73.32 |
| Halide perovskites | MatterSim | Force | 0.017866 | 0.011286 | 36.83 |
| Halide perovskites | MatterSim | Stress | 0.537511 | 0.499109 | 7.14 |
| Oxide perovskites | NEP89 | Energy | 0.367400 | 0.081703 | 77.76 |
| Oxide perovskites | NEP89 | Force | 0.123385 | 0.076486 | 38.01 |
| Oxide perovskites | NEP89 | Stress | 2.213536 | 1.961554 | 11.38 |
| Oxide perovskites | MatterSim | Energy | 0.167251 | 0.016113 | 90.37 |
| Oxide perovskites | MatterSim | Force | 0.059045 | 0.024979 | 57.69 |

| System | Model | Property | Base MAE | Fine-tuned MAE | Reduction (%) |
|---|---|---|---|---|---|
| Oxide perovskites | MatterSim | Stress | 1.719332 | 1.130664 | 34.24 |
| bcc high-entropy alloys | NEP89 | Energy | 0.093687 | 0.026120 | 72.12 |
| bcc high-entropy alloys | NEP89 | Force | 0.354551 | 0.289870 | 18.24 |
| bcc high-entropy alloys | NEP89 | Stress | 2.644616 | 1.056956 | 60.03 |
| bcc high-entropy alloys | MatterSim | Energy | 0.494968 | 0.006830 | 98.62 |
| bcc high-entropy alloys | MatterSim | Force | 0.249105 | 0.123648 | 50.36 |
| bcc high-entropy alloys | MatterSim | Stress | 5.503263 | 0.285654 | 94.81 |
| Nb–Ta–Ti–Hf refractory alloys | NEP89 | Energy | 0.608114 | 0.008489 | 98.60 |
| Nb–Ta–Ti–Hf refractory alloys | NEP89 | Force | 0.105098 | 0.063995 | 39.11 |
| Nb–Ta–Ti–Hf refractory alloys | MatterSim | Energy | 0.037560 | 0.001517 | 95.96 |
| Nb–Ta–Ti–Hf refractory alloys | MatterSim | Force | 0.057995 | 0.018223 | 68.58 |

Units: energy in eV/atom, force in eV/Å, stress in GPa. All values are computed from the corrected equally weighted structure-level MAEs; Nb–Ta–Ti–Hf has no stress rows.

**Table S6.** Runtime, throughput, peak GPU memory and completion of NEP89 for the sequential evaluation of 100 identical $Nb_7Ti_9$ supercells on an A100 GPU; the MatterSim results are given in the continuation of this table.

| Supercell | Atoms per structure | Formal runtime for 100 structures (s)<br>Median ± IQR | Structural throughput (structures/s) | Atomic throughput (atoms/s) | Peak GPU memory (GiB) | Completion rate (full runs) |
| --- | --- | --- | --- | --- | --- | --- |
| 5×5×5 | 2,000 | 88.895 ± 0.484 | 1.125 | 2,249.9 | 1.904 | 100%<br>5/5 runs |
| 6×6×6 | 3,456 | 90.974 ± 0.677 | 1.099 | 3,798.9 | 1.908 | 100%<br>5/5 runs |
| 7×7×7 | 5,488 | 92.471 ± 0.679 | 1.081 | 5,934.9 | 1.914 | 100%<br>5/5 runs |
| 8×8×8 | 8,192 | 95.455 ± 0.266 | 1.048 | 8,582.0 | 1.920 | 100%<br>5/5 runs |
| 9×9×9 | 11,664 | 99.238 ± 0.342 | 1.008 | 11,753.5 | 1.930 | 100%<br>5/5 runs |
| 10×10×10 | 16,000 | 103.131 ± 0.196 | 0.970 | 15,514.3 | 1.938 | 100%<br>5/5 runs |
| 11×11×11 | 21,296 | 108.919 ± 0.436 | 0.918 | 19,552.1 | 1.941 | 100%<br>5/5 runs |
| 12×12×12 | 27,648 | 115.499 ± 0.135 | 0.866 | 23,937.9 | 1.957 | 100%<br>5/5 runs |
| 13×13×13 | 35,152 | 123.856 ± 0.647 | 0.807 | 28,381.4 | 1.977 | 100%<br>5/5 runs |
| 14×14×14 | 43,904 | 133.104 ± 0.630 | 0.751 | 32,984.7 | 1.990 | 100%<br>5/5 runs |
| 15×15×15 | 54,000 | 143.669 ± 1.429 | 0.696 | 37,586.3 | 2.002 | 100%<br>5/5 runs |

Each run contains 100 identical structures and was repeated independently five times. Throughput and peak GPU memory are medians over the five valid runs, and the completion-rate denominator is 500 structures. IQR is the difference between the third and first quartiles.

**Table S6 (continued).** Runtime, throughput, peak GPU memory and completion rate of MatterSim for 5×5×5 to 15×15×15 supercells.

| Supercell | Atoms per structure | Formal runtime for 100 structures (s)<br>Median ± IQR | Structural throughput (structures/s) | Atomic throughput (atoms/s) | Peak GPU memory (GiB) | Completion rate (full runs) |
|---|---|---|---|---|---|---|
| 5×5×5 | 2,000 | 23.925 ± 0.099 | 4.180 | 8,359.6 | 9.167 | 100%<br>5/5 runs |
| 6×6×6 | 3,456 | 39.634 ± 0.302 | 2.523 | 8,719.8 | 15.202 | 100%<br>5/5 runs |
| 7×7×7 | 5,488 | 62.961 ± 0.481 | 1.588 | 8,716.5 | 23.802 | 100%<br>5/5 runs |
| 8×8×8 | 8,192 | 92.900 ± 0.701 | 1.076 | 8,818.1 | 35.128 | 100%<br>5/5 runs |
| 9×9×9 | 11,664 | 132.398 ± 0.987 | 0.755 | 8,809.8 | 50.065 | 100%<br>5/5 runs |
| 10×10×10 | 16,000 | 182.975 ± 1.502 | 0.547 | 8,744.3 | 67.692 | 100%<br>5/5 runs |
| 11×11×11 | 21,296 | , | , | , | , | 0%<br>0/5 runs |
| 12×12×12 | 27,648 | , | , | , | , | 0%<br>0/5 runs |
| 13×13×13 | 35,152 | , | , | , | , | 0%<br>0/5 runs |
| 14×14×14 | 43,904 | , | , | , | , | 0%<br>0/5 runs |
| 15×15×15 | 54,000 | , | , | , | , | 0%<br>0/5 runs |

All five runs at each size from 11×11×11 to 15×15×15 ended with CUDA OOM, with 0/500 structures completed. Dashes indicate that no valid formal-run statistics are available.

# S8 Supplementary Figures

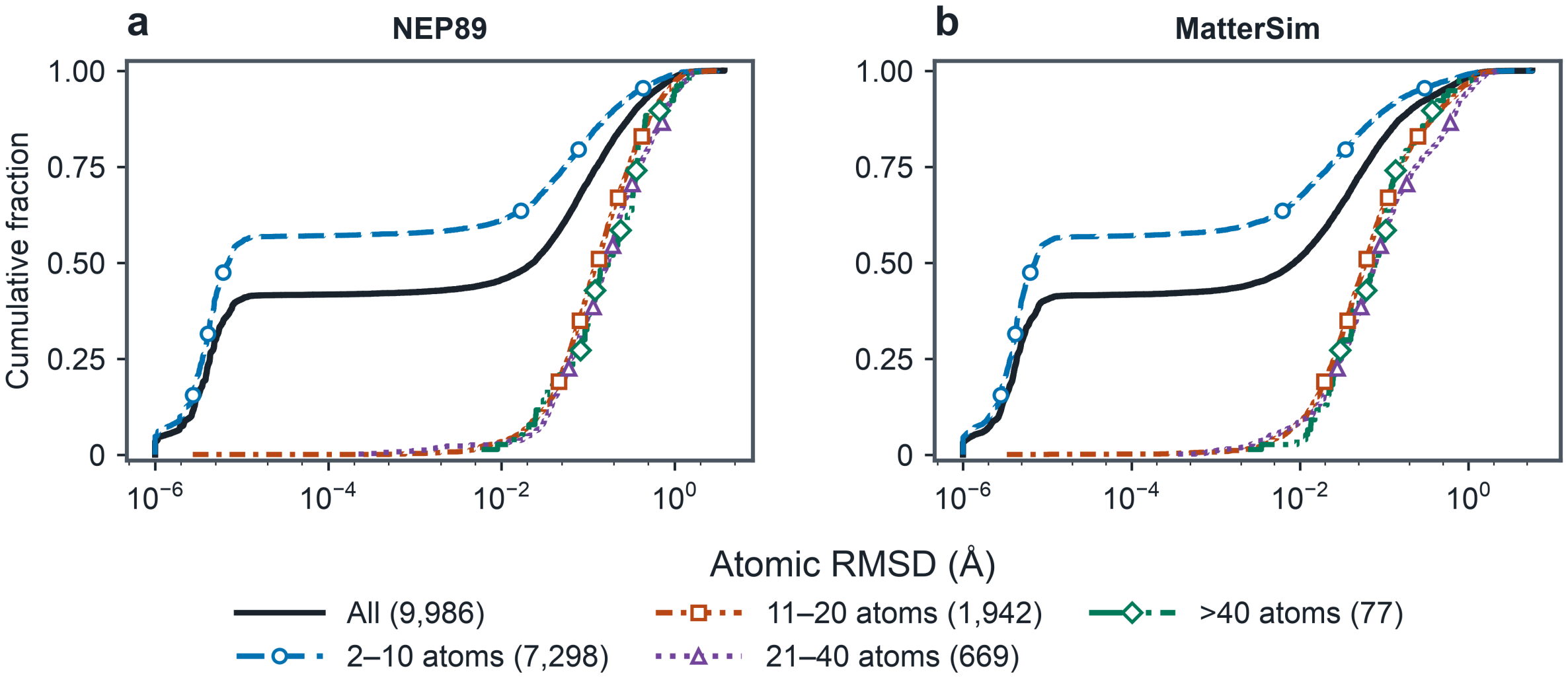

**Figure S1-1.** Cumulative distributions of atomic RMSD between the endpoints optimized from the unrelaxed OQMD input structures and the paired DFT-relaxed structures. (a) Base NEP89; (b) base MatterSim. Both models perform variable-cell optimization from the same unrelaxed input structures, and each endpoint is compared with the DFT-relaxed structure from the same calculation lineage. Curves are shown for all matched samples ($n = 9,986$) and for structures with 2–10 ($n = 7,298$), 11–20 ($n = 1,942$), 21–40 ($n = 669$) and more than 40 atoms ($n = 77$).

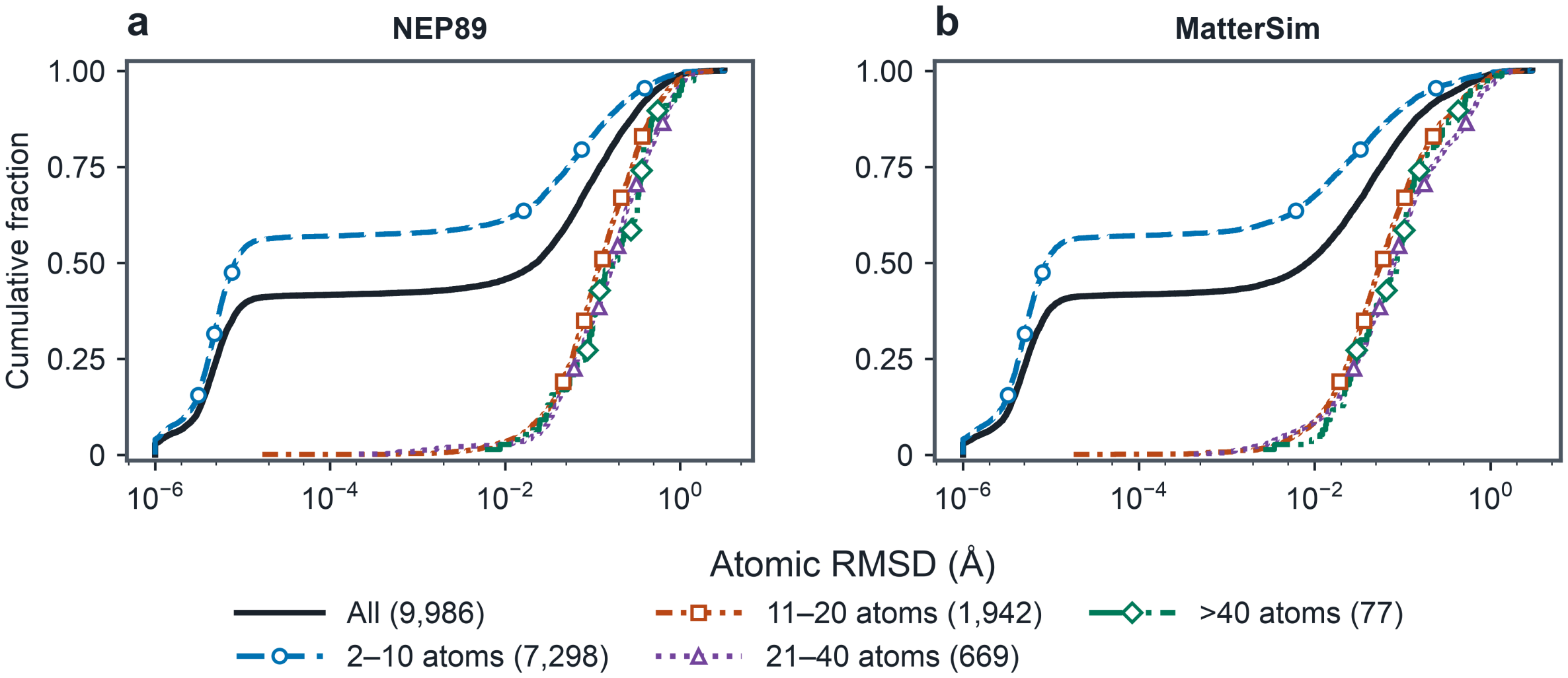

**Figure S1-2.** Cumulative distributions of atomic RMSD between the endpoints re-optimized from the DFT-relaxed structures and the same DFT references. (a) Base NEP89; (b) base

MatterSim. The DFT-relaxed structure of each sample serves as both the starting point and the reference, so the distribution measures how far re-optimization with the model moves the structure away from the DFT reference. Atom-count strata are as in Figure S1-1.

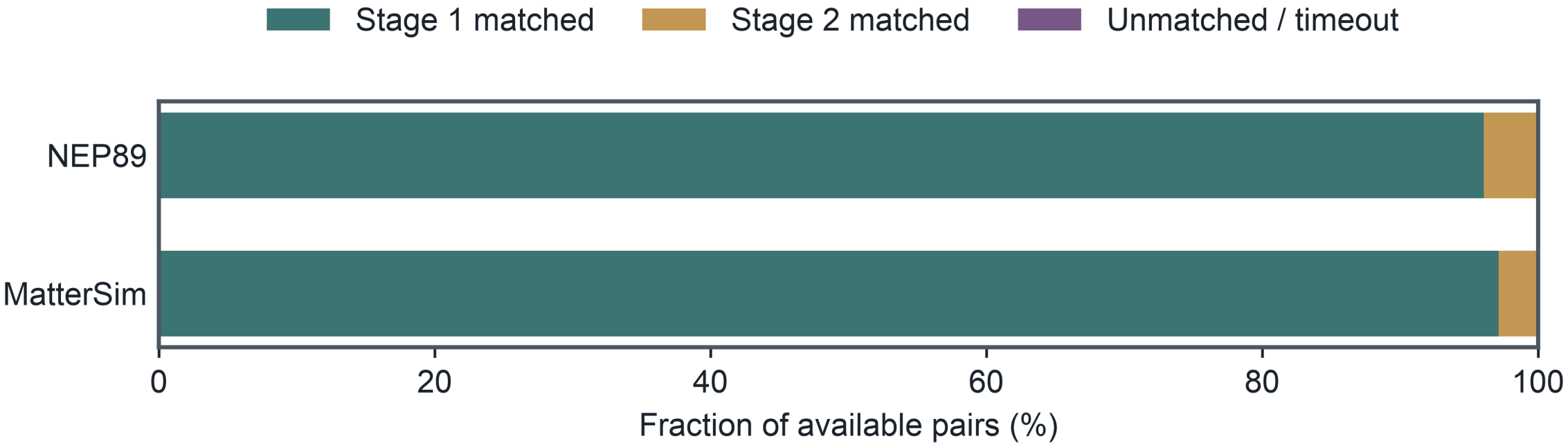

| Model | Stage 1 | Stage 2 | Unmatched | Total matched |
| --- | ---: | ---: | ---: | ---: |
| NEP89 | 9,598 | 391 | 0 | 9,989/9,989 |
| MatterSim | 9,704 | 283 | 2 | 9,987/9,989 |

**Figure S2-1.** Tiered structure-matching statistics between the endpoints optimized from the unrelaxed OQMD input structures and the paired DFT-relaxed structures. The horizontal axis shows base NEP89 and base MatterSim, and the vertical axis gives the fraction of each category among all 9,989 pairs of available model endpoints and DFT reference structures. Each stacked bar has three categories: blue, matched directly in the first tier; orange, matched in the second tier after failing the first; red, unmatched in both tiers.

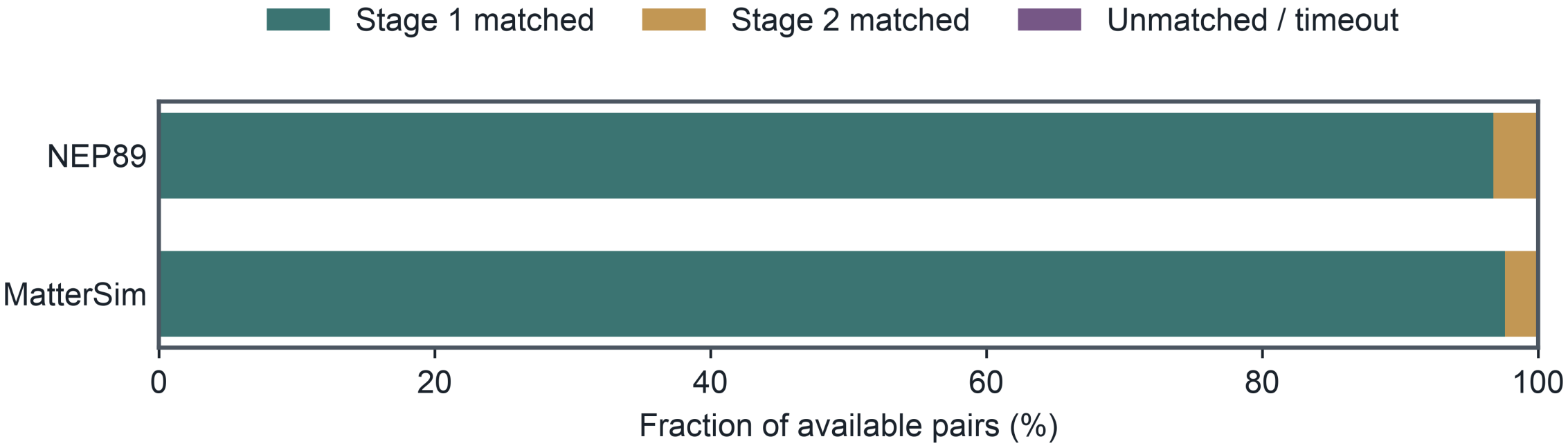

| Model | Stage 1 | Stage 2 | Unmatched | Total matched |
| --- | ---: | ---: | ---: | ---: |
| NEP89 | 9,667 | 322 | 0 | 9,989/9,989 |
| MatterSim | 9,751 | 237 | 1 | 9,988/9,989 |

**Figure S2-2.** Tiered structure-matching statistics between the endpoints re-optimized from the DFT-relaxed structures and the same DFT references. The horizontal axis shows base NEP89 and base MatterSim, and the vertical axis gives the fraction of each matching category among the 9,989 available pairs. Blue, orange and red segments denote direct matching in the first tier, matching in the second tier and no match in either tier, respectively.

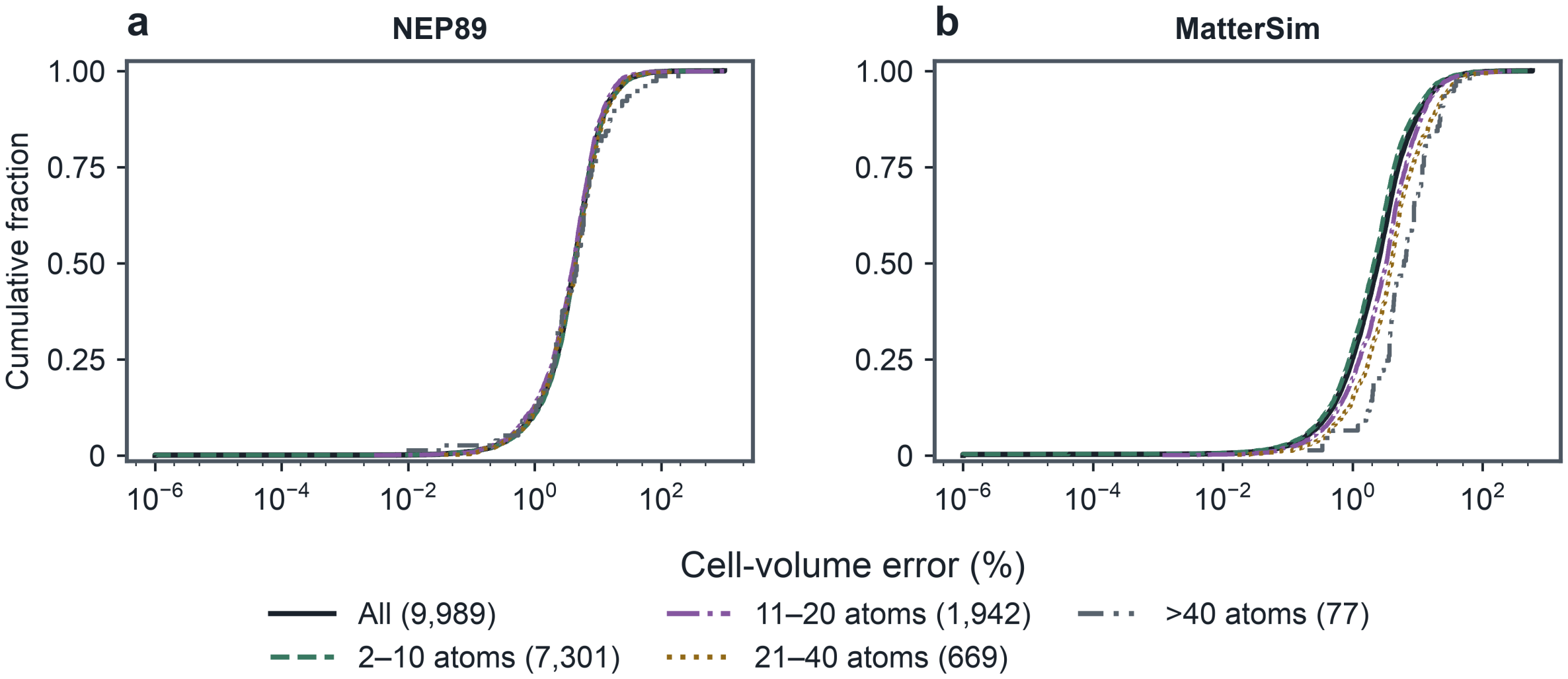

**Figure S3-1.** Cumulative distributions of cell-volume error between the endpoints optimized from the unrelaxed OQMD input structures and the paired DFT-relaxed structures. (a) Base NEP89; (b) base MatterSim. The horizontal axis is the absolute relative volume error of the model endpoint with respect to the DFT reference, $\Delta V = 100\% \times |V_{model} - V_{ref}|/V_{ref}$, on a logarithmic scale; the vertical axis is the fraction of structures with a volume error not exceeding a given value. Curves are shown for all samples ($n = 9,989$) and for structures with 2–10 ($n = 7,301$), 11–20 ($n = 1,942$), 21–40 ($n = 669$) and more than 40 atoms ($n = 77$).

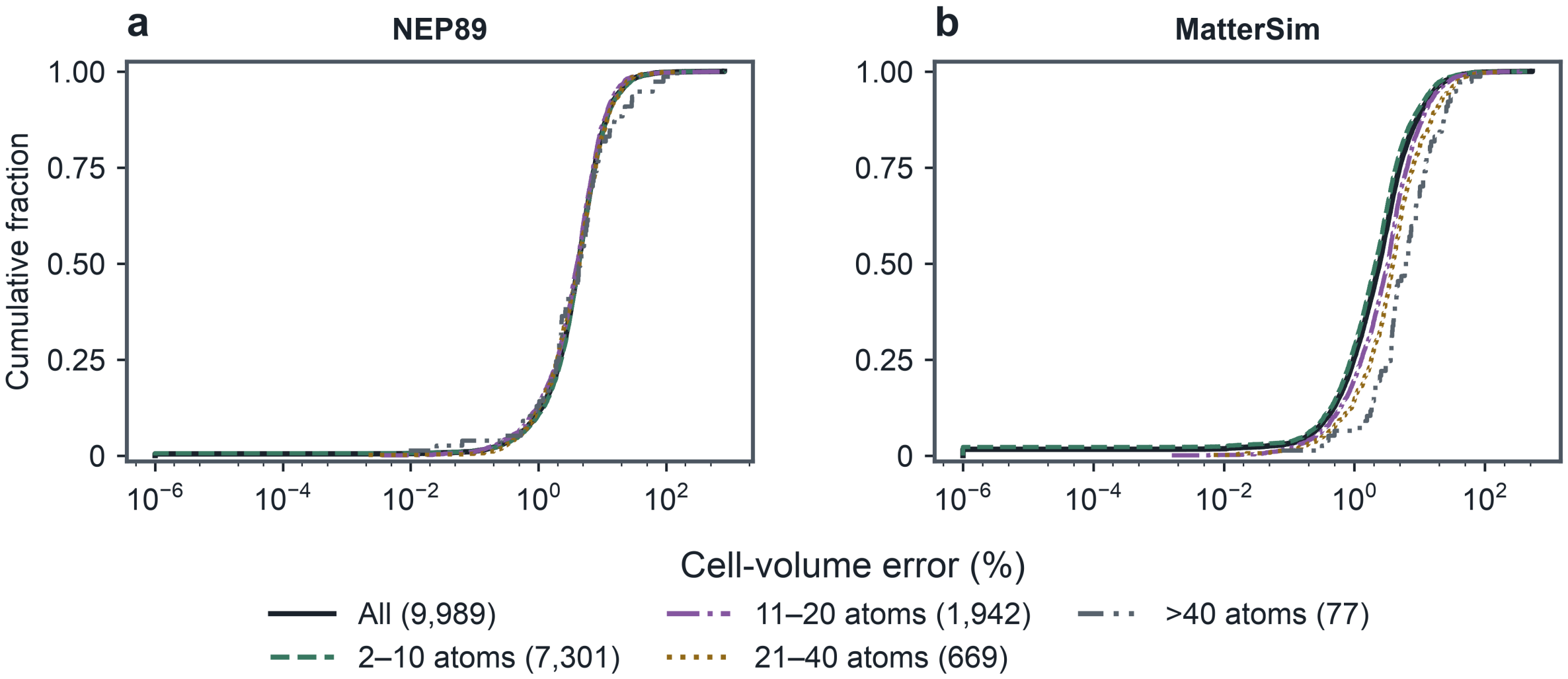

**Figure S3-2.** Cumulative distributions of cell-volume error between the endpoints re-optimized from the DFT-relaxed structures and the same DFT references. (a) Base NEP89; (b) base MatterSim. The DFT-relaxed structure is used as the starting point, and the cell volume of the model endpoint is compared with that of the original DFT reference to characterize the volume drift caused by re-optimization. The horizontal axis is the absolute relative volume error, $\Delta V = 100\% \times |V_{model} - V_{ref}|/V_{ref}$, on a logarithmic scale; the vertical axis is the fraction of structures with an error not exceeding a given value. Atom-count strata are as in Figure S3-1.

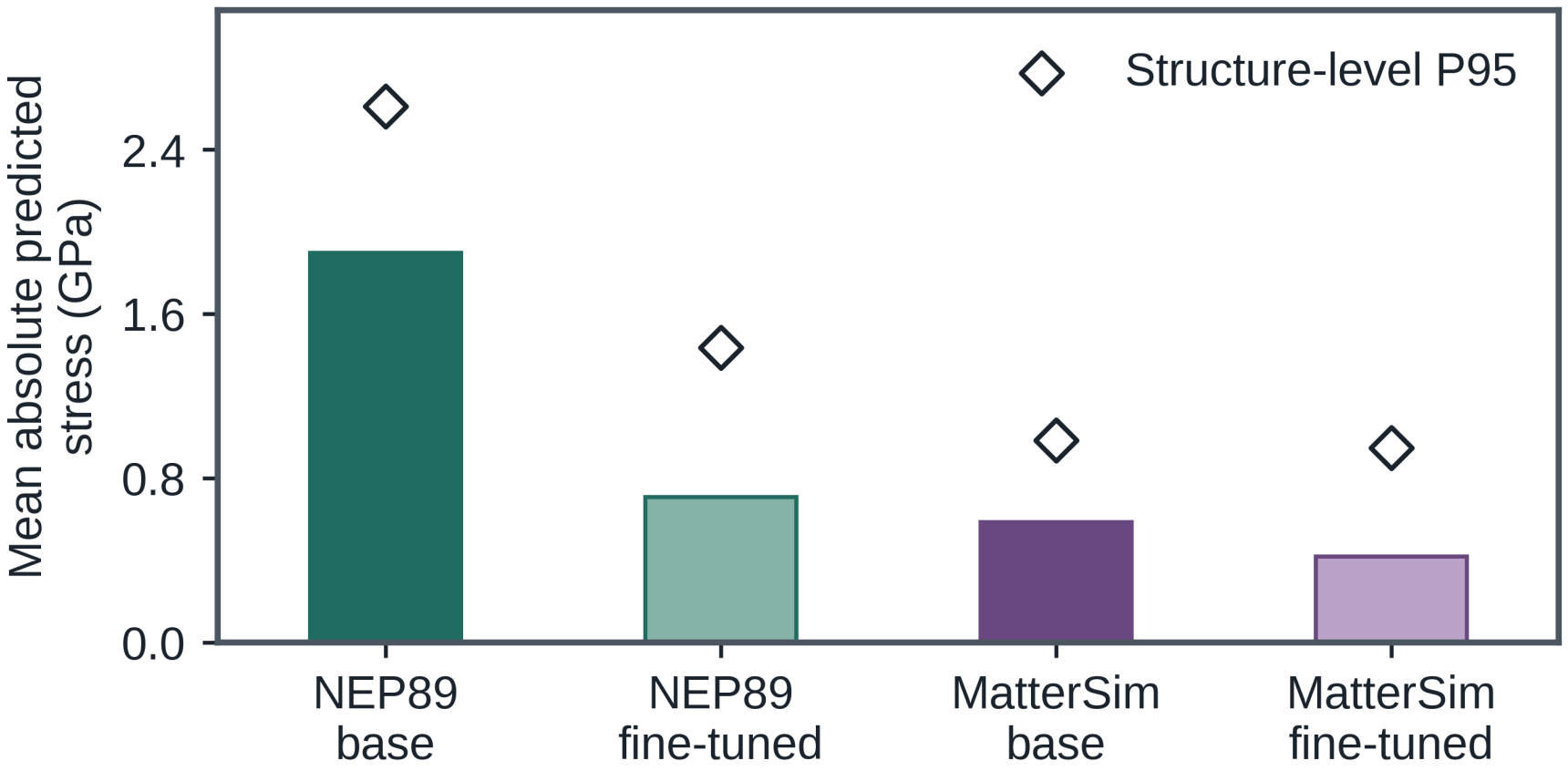

**Figure S4.** Predicted stresses of the four models relative to zero on the Nb–Ta–Ti–Hf low-residual-force reference configurations. The 201 reference configurations with a maximum atomic force not exceeding 0.05 eV/Å along the DFT relaxation trajectories were selected; their subset indices were mapped back to the original frame indices of the full 649-configuration test set using the extraction list, and the model single-point stress predictions for the same configurations were used. For each structure, the arithmetic mean of the absolute values of the six independent stress components (xx, yy, zz, yz, xz and xy) was computed first, and the structure-level values were then averaged with equal weights. From left to right, the horizontal axis shows base NEP89, fine-tuned NEP89, base MatterSim and fine-tuned MatterSim, in dark blue, light blue, dark orange and light orange, respectively; the vertical axis is in GPa. Bar heights give the overall mean of the structure-level mean absolute stress, and open diamonds mark the 95th percentile (P95) of the same distribution. The mean/P95 values of the four models are 1.8987/2.6099, 0.7101/1.4366, 0.5863/0.9858 and 0.4206/0.9489 GPa, respectively. Because the dataset lacks DFT stress labels, zero is used as the reference, and the figure describes the magnitude of the model-predicted stresses.

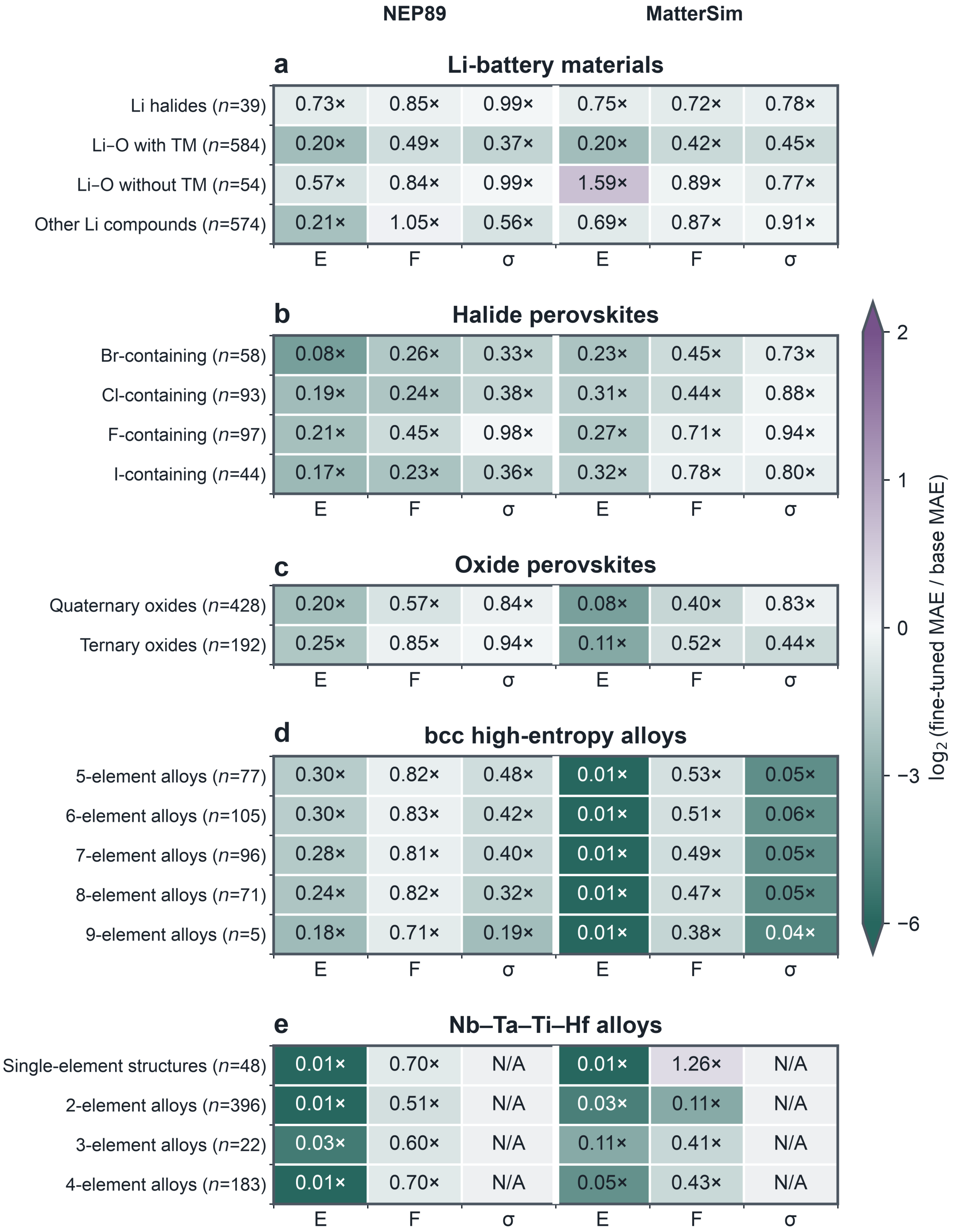

NEP89 | MatterSim

a Li-battery materials

| | E | F | σ | E | F | σ |
|---|---|---|---|---|---|---|
| Li halides (*n*=39) | 0.73× | 0.85× | 0.99× | 0.75× | 0.72× | 0.78× |
| Li–O with TM (*n*=584) | 0.20× | 0.49× | 0.37× | 0.20× | 0.42× | 0.45× |
| Li–O without TM (*n*=54) | 0.57× | 0.84× | 0.99× | 1.59× | 0.89× | 0.77× |
| Other Li compounds (*n*=574) | 0.21× | 1.05× | 0.56× | 0.69× | 0.87× | 0.91× |

b Halide perovskites

| | E | F | σ | E | F | σ |
|---|---|---|---|---|---|---|
| Br-containing (*n*=58) | 0.08× | 0.26× | 0.33× | 0.23× | 0.45× | 0.73× |
| Cl-containing (*n*=93) | 0.19× | 0.24× | 0.38× | 0.31× | 0.44× | 0.88× |
| F-containing (*n*=97) | 0.21× | 0.45× | 0.98× | 0.27× | 0.71× | 0.94× |
| I-containing (*n*=44) | 0.17× | 0.23× | 0.36× | 0.32× | 0.78× | 0.80× |

c Oxide perovskites

| | E | F | σ | E | F | σ |
|---|---|---|---|---|---|---|
| Quaternary oxides (*n*=428) | 0.20× | 0.57× | 0.84× | 0.08× | 0.40× | 0.83× |
| Ternary oxides (*n*=192) | 0.25× | 0.85× | 0.94× | 0.11× | 0.52× | 0.44× |

d bcc high-entropy alloys

| | E | F | σ | E | F | σ |
|---|---|---|---|---|---|---|
| 5-element alloys (*n*=77) | 0.30× | 0.82× | 0.48× | 0.01× | 0.53× | 0.05× |
| 6-element alloys (*n*=105) | 0.30× | 0.83× | 0.42× | 0.01× | 0.51× | 0.06× |
| 7-element alloys (*n*=96) | 0.28× | 0.81× | 0.40× | 0.01× | 0.49× | 0.05× |
| 8-element alloys (*n*=71) | 0.24× | 0.82× | 0.32× | 0.01× | 0.47× | 0.05× |
| 9-element alloys (*n*=5) | 0.18× | 0.71× | 0.19× | 0.01× | 0.38× | 0.04× |

e Nb–Ta–Ti–Hf alloys

| | E | F | σ | E | F | σ |
|---|---|---|---|---|---|---|
| Single-element structures (*n*=48) | 0.01× | 0.70× | N/A | 0.01× | 1.26× | N/A |
| 2-element alloys (*n*=396) | 0.01× | 0.51× | N/A | 0.03× | 0.11× | N/A |
| 3-element alloys (*n*=22) | 0.03× | 0.60× | N/A | 0.11× | 0.41× | N/A |
| 4-element alloys (*n*=183) | 0.01× | 0.70× | N/A | 0.05× | 0.43× | N/A |

$\log_2$ (fine-tuned MAE / base MAE)
2
1
0
−3
−6

**Figure S5.** Ratios of property-prediction MAEs after and before fine-tuning for the compositional groups of the five target material systems. (a) Lithium-battery-related materials, divided into halogen-containing lithium compounds ($n = 39$), transition-metal-containing Li–O compounds ($n = 584$), transition-metal-free Li–O compounds ($n = 54$) and other lithium compounds ($n = 574$); TM denotes transition metal. (b) Halide perovskites, showing the Br-, Cl-, F- and I-containing groups with 58, 93, 97 and 44 samples, respectively. (c) Oxide perovskites, showing quaternary and ternary oxides with 428 and 192 samples, respectively; the number of components is the number of distinct elements in the structure. (d) bcc high-entropy alloys, grouped by the number of elements into five- to nine-element groups with 77, 105, 96, 71 and 5 samples, respectively. (e) Nb–Ta–Ti–Hf, showing from top to bottom unary configurations ($n = 48$) and the binary ($n = 396$), ternary ($n = 22$) and quaternary ($n = 183$) groups, 649 configurations in total. Subgroups with fewer than 5 configurations are omitted from the panels, accounting for 4 of 296 halide-perovskite and 2 of 356 bcc high-entropy-alloy test structures.

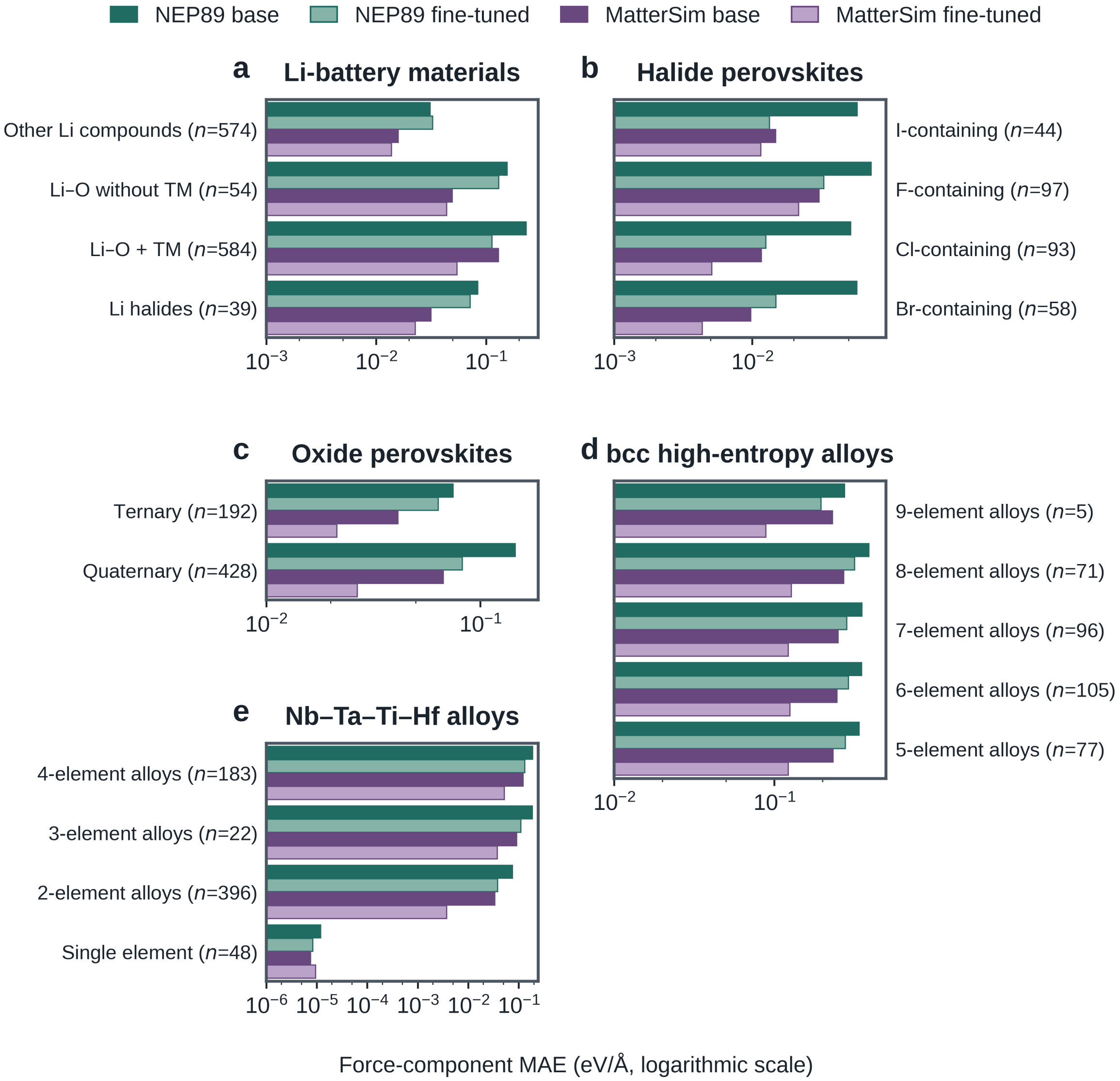

NEP89 base
NEP89 fine-tuned
MatterSim base
MatterSim fine-tuned
a Li-battery materials
Other Li compounds ($n$=574)
Li–O without TM ($n$=54)
Li–O + TM ($n$=584)
Li halides ($n$=39)
$10^{-3}$ $10^{-2}$ $10^{-1}$
b Halide perovskites
I-containing ($n$=44)
F-containing ($n$=97)
Cl-containing ($n$=93)
Br-containing ($n$=58)
$10^{-3}$ $10^{-2}$
c Oxide perovskites
Ternary ($n$=192)
Quaternary ($n$=428)
$10^{-2}$ $10^{-1}$
d bcc high-entropy alloys
9-element alloys ($n$=5)
8-element alloys ($n$=71)
7-element alloys ($n$=96)
6-element alloys ($n$=105)
5-element alloys ($n$=77)
$10^{-2}$ $10^{-1}$
e Nb–Ta–Ti–Hf alloys
4-element alloys ($n$=183)
3-element alloys ($n$=22)
2-element alloys ($n$=396)
Single element ($n$=48)
$10^{-6}$ $10^{-5}$ $10^{-4}$ $10^{-3}$ $10^{-2}$ $10^{-1}$
Force-component MAE (eV/Å, logarithmic scale)

**Figure S6.** Force-prediction errors of the base and fine-tuned models for the compositional groups of the five target material systems. (a) Lithium-battery-related materials, from top to bottom: other lithium compounds ($n = 574$), transition-metal-free Li–O compounds ($n = 54$), transition-metal-containing Li–O compounds ($n = 584$) and halogen-containing lithium compounds ($n = 39$). (b) Halide perovskites, from top to bottom: the I-, F-, Cl- and Br-containing groups with 44, 97, 93 and 58 samples, respectively. (c) Oxide perovskites, from top to bottom: the ternary ($n = 192$) and quaternary ($n = 428$) groups. (d) bcc high-entropy alloys, from top to bottom: the nine-, eight-, seven-, six- and five-element groups with 5, 71, 96, 105 and 77 samples, respectively. (e) Nb–Ta–Ti–Hf, from top to bottom: the quaternary ($n = 183$), ternary ($n = 22$) and binary ($n = 396$) groups and unary configurations ($n = 48$), 649 configurations in total. Subgroups with fewer than 5 configurations are omitted from the panels, accounting for 4 of 296 halide-perovskite and 2 of 356 bcc high-entropy-alloy test structures.

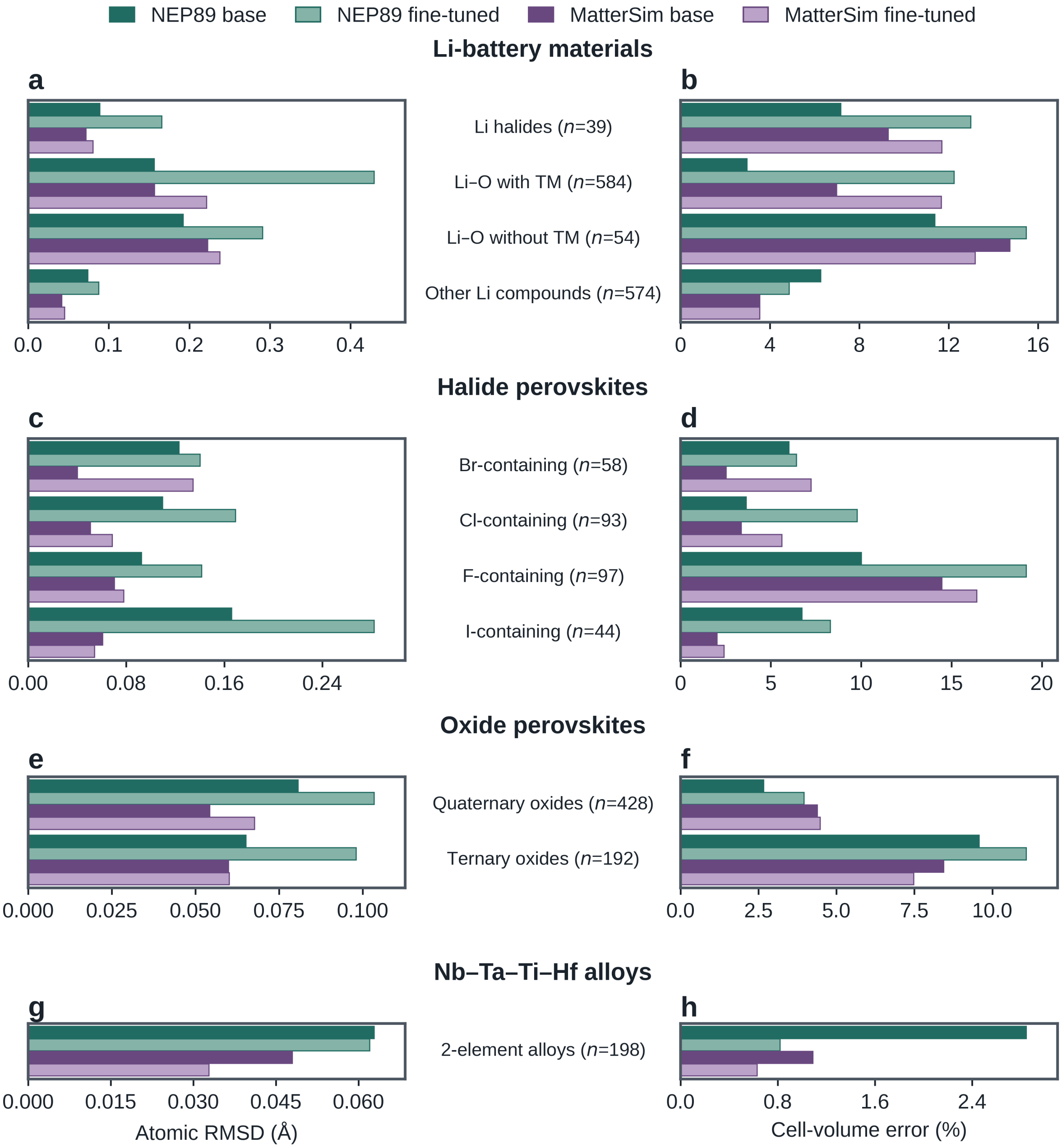

NEP89 base
NEP89 fine-tuned
MatterSim base
MatterSim fine-tuned
Li-battery materials
a
Li halides ($n$=39)
Li–O with TM ($n$=584)
Li–O without TM ($n$=54)
Other Li compounds ($n$=574)
0.0 0.1 0.2 0.3 0.4
b
0 4 8 12 16
Halide perovskites
c
Br-containing ($n$=58)
Cl-containing ($n$=93)
F-containing ($n$=97)
I-containing ($n$=44)
0.00 0.08 0.16 0.24
d
0 5 10 15 20
Oxide perovskites
e
Quaternary oxides ($n$=428)
Ternary oxides ($n$=192)
0.000 0.025 0.050 0.075 0.100
f
0.0 2.5 5.0 7.5 10.0
Nb–Ta–Ti–Hf alloys
g
2-element alloys ($n$=198)
0.000 0.015 0.030 0.045 0.060
Atomic RMSD (Å)
h
0.0 0.8 1.6 2.4
Cell-volume error (%)

**Figure S7.** Atomic RMSD and cell-volume errors of the model-optimized endpoints relative to the reference configurations for the compositional groups of four target material systems. Each model performs variable-cell optimization from the same reference configurations. The four rows correspond to lithium-battery-related materials, halide perovskites, oxide perovskites and Nb–Ta–Ti–Hf; the left column shows atomic RMSD and the right column the absolute relative volume error, both on linear scales. Panels: (a) RMSD and (b) volume error for lithium-battery-related materials; (c) RMSD and (d) volume error for halide perovskites; (e) RMSD and (f) volume error for oxide perovskites; (g) RMSD and (h) volume error for Nb–Ta–Ti–Hf.

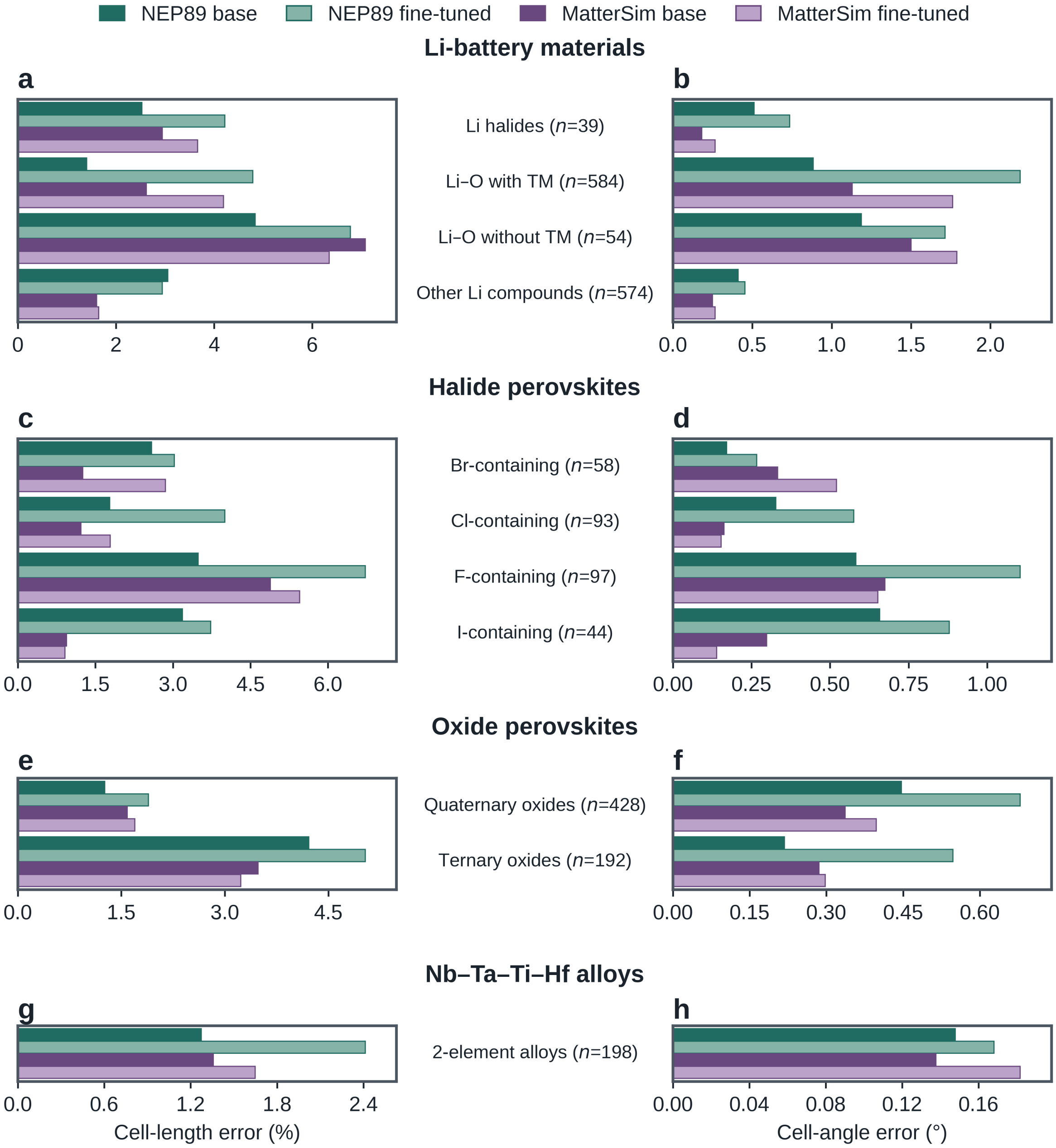

**Figure S8.** Cell-length and cell-angle errors of the model-optimized endpoints for the compositional groups of four target material systems. Each model performs variable-cell optimization from the reference configurations, and the optimized cell is compared with that reference structure. The four rows correspond to lithium-battery-related materials, halide perovskites, oxide perovskites and Nb–Ta–Ti–Hf. Panels: (a) cell-length error and (b) cell-angle error for lithium-battery-related materials; (c) cell-length error and (d) cell-angle error for halide

perovskites; (e) cell-length error and (f) cell-angle error for oxide perovskites; (g) cell-length error and (h) cell-angle error for Nb–Ta–Ti–Hf.

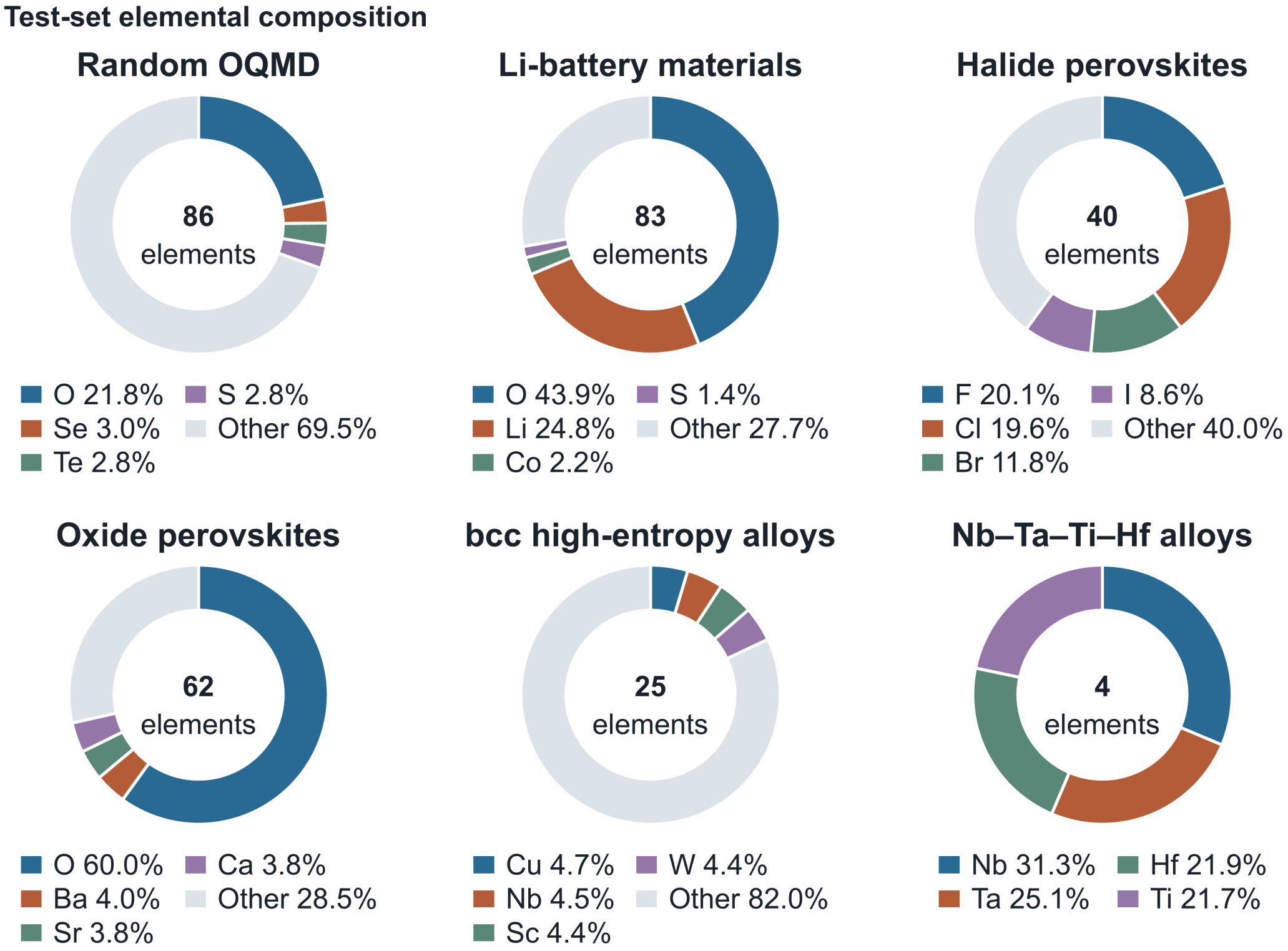

Figure S9. Elemental composition of the six test systems evaluated for NEP89 and MatterSim. The six donut charts, from left to right and top to bottom, correspond to random OQMD, lithium-battery-related materials, halide perovskites, oxide perovskites, bcc high-entropy alloys and Nb–Ta–Ti–Hf. Sector areas give the fraction of atoms of each element after pooling all atoms in the corresponding test set, not the fraction of structures containing that element; each chart labels the four most abundant elements, and the remaining elements are grouped as Other. The central number gives the number of distinct elements in each test set: 86, 83, 40, 62, 25 and 4, respectively. Colors are assigned within each chart according to its element fractions.